\documentclass[11pt]{article}

\pdfoutput=1
\usepackage[pdftex]{color}
\usepackage{amssymb}
\usepackage{amsthm}
\usepackage{amsmath}
\usepackage{latexsym}
\usepackage{amscd}
\usepackage{graphicx}
\usepackage[pdftex, colorlinks=true, citecolor=green]{hyperref}
\usepackage{lscape}
\usepackage{setspace}
\usepackage{multirow}

\newcommand{\ds}{\displaystyle}

\newcommand{\ben}{\begin{equation}}     
\newcommand{\eeqn}{\end{equation}}
\newcommand{\bey}{\begin{eqnarray}}
\newcommand{\eey}{\end{eqnarray}}

\newtheorem{thm}{Theorem}[section]

\newtheorem{defn}[thm]{Definition}

\begin{document}
\vspace{1.5cm}
\noindent {\bf {\Large Effects of negative connections in a family of three-dimensional\\
Complex Quadratic Networks}}

\vspace{4mm}
\noindent {\large Anca R\v{a}dulescu$^{*,1}$, Alexander Preston$^2$}

\noindent $^1$ Department of Mathematics, State University of New York at New Paltz, NY 12561, 

$^2$ New Paltz Central School District, New Paltz, NY 12561.

\begin{abstract}
The geometry of equi-M sets of complex quadratic networks, defined as the parameter loci for which the critical orbit remains bounded, has proved useful in differentiating between networks derived from empirical data. However, understanding how the geometry of the equi-M set encodes the possible combinatorics of the network dynamics is highly nontrivial, even for relatively simple network architectures. In this study, we investigate the emergence of cusps in equi-$M$ sets and the dependence of their location and orientation on signed connectivity. Motivated by the close correspondence observed numerically between the boundaries of the equi-M set and the main equi-cardioid near their cusps, we pursue an analytical characterization of the latter. We consider a family of three-dimensional feed-forward networks with signed unit weights, for which we first classify the equi-M sets numerically. For four selected configurations, we then characterize analytically the entire boundary of the main equi-cardioid (the parameter locus for attracting fixed points), including its cusps and their orientations. We show that networks with identical topology and identical numbers of negative connections can exhibit different numbers of cusps, and that changing the sign of a single connection can reverse the orientation of a cusp. These results establish the importance of the placement of negative connections in shaping network dynamics and support the interpretation of cusp-like features of equi-M sets in terms of the underlying dynamical combinatorics.
\end{abstract}

\section{Introduction}

The classical Mandelbrot set provides a geometric framework for organizing the dynamical combinatorics of complex quadratic iterations~\cite{milnor2011dynamics,douady1985dynamics}. Since the behavior of critical orbits plays a central role in determining the global dynamics of complex polynomials, the geometry of the Mandelbrot set reflects many essential dynamical properties of the quadratic family $f_c(z)=z^2+c$. The set is an interesting fractal that has been studied for decades and remains a staple in the field of discrete dynamics.
In our work we have explored whether this approach can be used to assess dynamics in networks of coupled quadratic maps by looking at properties of the critical orbit (that starts with all nodes in the network equal to 0~\cite{Ariel,radulescu2019asymptotic,radulescu2026asymptotic}). More specifically, we consider networks in which the coupled nodes are identical complex quadratic maps, with coupling specified by the binary adjacency matrix $A \in \mathbb{R}^{n \times n}$ and weights $g \in \mathbb{R}^{n \times n}$. The overall evolution of this discrete system takes the form of an iteration in $\mathbb{C}^n$, which acts in each component as
\begin{equation*} 
z_k \mapsto \left(\sum_{j = 1}^n A_{kj} g_{kj} z_j\right)^2 + c
\end{equation*}

\noindent Since nodes have the same intrinsic dynamics dictated by the parameter $c$, the emerging network dynamics are a direct reflection of the value of $c$ and of the specific  $(A, g)$ network architecture at play. In our previous work, we established the existence of an escape radius for complex quadratic networks and derived a simple formula for computing it in the particular case of feed-forward networks~\cite{radulescu2019asymptotic}. By analogy with the classical Mandelbrot set, we introduced the following definition.

\begin{defn}
For a complex quadratic network ${\cal N}$ with fixed architecture,
the equi-M set ${\cal M}({\cal N})$ is the locus of parameters $c\in\mathbb{C}$
for which the critical orbit (the orbit initiated at
$\mathbf{0}\in\mathbb{C}^n$) remains bounded. We additionally defined, for each node $z_k$ the node-wise equi-M set ${\cal M}(z_k)$ as the locus of parameters $c\in\mathbb{C}$ for which the component $z_k$ of the critical orbit remains bounded in $\mathbb{C}$.
\end{defn}

Unlike the classical Mandelbrot set, the equi-M set is no longer, in general, equivalent to the connectedness locus, nor does it provide a comprehensive atlas of the possible combinatorics of the underlying dynamical system~\cite{radulescu2026asymptotic}. These
combinatorics are considerably richer in the case of networks, where attractors of different periods may coexist. Consequently, the familiar organization of the classical Mandelbrot set into distinct hyperbolic components associated with different combinatorics~\cite{milnor2000periodic} does not carry over directly to network dynamics, and neither do other properties of the set -- such as connectedness~\cite{douady1982iteration}. Nevertheless, one can still define the analogues of the classical main cardioid and of the regions corresponding to attracting periodic orbits of higher periods, although these regions are considerably more difficult to characterize and need not be mutually disjoint.

\begin{defn}
For a complex quadratic network with fixed architecture, the main equi-cardioid is the locus of parameters $c\in\mathbb{C}$ for which the network admits an attracting fixed point.
\end{defn}

As we demonstrated in our previous work, even in the
case of networks of two coupled nodes, the existence of an attracting fixed point does not guarantee boundedness of the critical orbit~\cite{radulescu2026asymptotic}. Hence the main equi-cardioid need not be entirely contained in the equi-M set. Interestingly, however, our study revealed that the boundary of the equi-M set tends to follow quite closely the boundary of the main equi-cardioid in the vicinity of its cusps. This observation proved particularly useful in our numerical investigations of networks derived from functional brain connectome data, where the number, location and orientation of cusp-like features emerged
as distinctive and potentially useful geometric characteristics of the
corresponding equi-M sets.

The close correspondence between the two boundaries
in the vicinity of these features suggests that their
geometry is not merely a visual characteristic of the
equi-M set, but also carries information about the
underlying network dynamics. This motivates our present analytical investigation of the geometry of the main equi-cardioid, and in particular of the mechanisms responsible for the emergence of additional cusps and changes in their orientation.

\subsection{A three-dimensional family of signed feed-forward CQNs}

In our previous work, we investigated analytically the geometry of equi-M sets for several families of two-dimensional networks~\cite{radulescu2026asymptotic}. While our analysis was not exhaustive, our study suggested that, in dimension two, equi-M sets are connected and exhibit a single right-oriented cusp. However, our numerical investigations of networks derived from functional connectome data suggest that these properties do not necessarily persist in higher dimensions, where we have observed both disconnected equi-M sets and left-oriented cusp-like features~\cite{radulescu2023synchronization,radulescu2023computing,radulescu2025connectomes}. We conjectured that these two phenomena may be related, and that their emergence is closely tied to both the number and the placement of negative connections within the network. Here, we investigate this hypothesis in the simplified setting of three-dimensional feed-forward networks with positive unit self-loops, in which all other nonzero connections have weights either $+1$ or $-1$. This framework provides a natural signed extension of networks with binary adjacency matrices. The restriction to three nodes and signed unit weights creates a sufficiently rich range of combinatorial possibilities to generate qualitatively distinct dynamics, while keeping their analytical investigation tractable. Let us additionally note that, based on our previous analytical investigations of specific network families, as well as on our more extensive numerical observations, both the emergence of additional cusps and the loss of connectedness of the equi-M set appear to require a network dimension of at least three. 

\begin{figure}[h!]
\begin{center}
\includegraphics[width=0.9\textwidth]{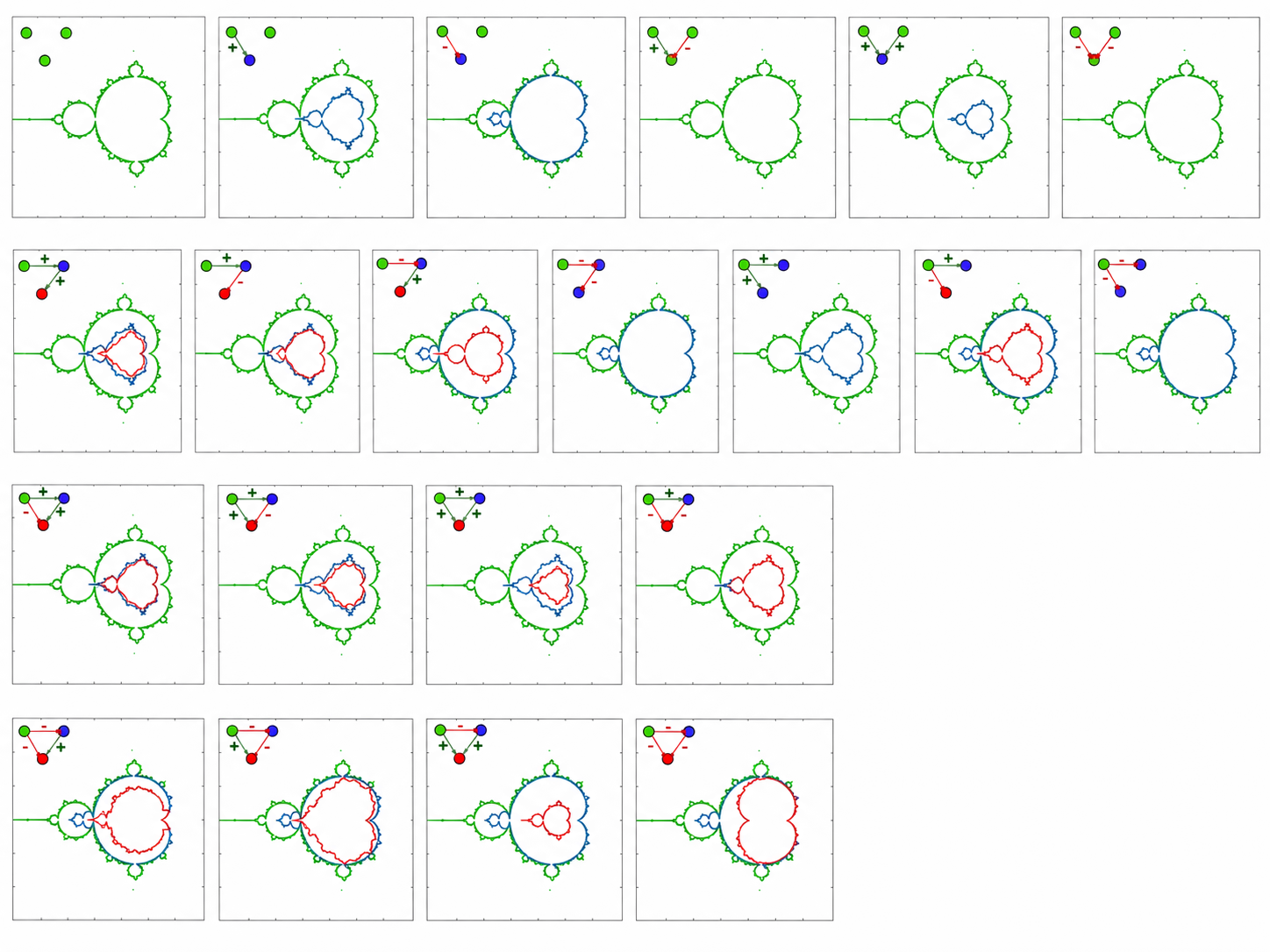}
\end{center}
\caption{\small \emph{{\bf Classification of three-dimensional signed feed-forward complex quadratic networks} with positive unit self-loops and nonzero connection weights in $\{-1,1\}$, up to relabeling of the nodes. For each of the 21 configurations, the network architecture is illustrated in the upper left corner of the corresponding panel, and the individual node-wise equi-M sets are represented by their contours, with colors matching those of the corresponding nodes. Coinciding contours reflect identical node-wise equi-M sets, which may result from synchronization. The sets were computed in MATLAB using an escape radius of $R=20$ and 100 iterations. The configurations are organized according to the number of connections between distinct nodes, illustrating the increasing diversity of equi-M set geometries as connectivity increases. The last four configurations constitute the subfamily selected for our subsequent analytical investigation.}}
\label{classification}
\end{figure}

Signed three-node feed-forward architectures have received considerable attention in the study of biological networks~\cite{milo2002network,shi2019dynamics}, where different arrangements of activating and repressing interactions have been shown to produce distinct dynamical functions~\cite{mangan2003structure}. Here, we investigate the effects of such arrangements within the framework of complex quadratic networks.

We first enumerate all network configurations within this family,
up to relabeling of the nodes. The resulting 21 network configurations are illustrated in Figure~\ref{classification}, together with their corresponding weight matrices and numerically computed equi-M sets. In each case, we also illustrate the contours of the individual node-wise
equi-M sets, allowing us to distinguish the contributions of the three nodes to the geometry of the network equi-M set. Note that, since the networks are all feed-forward, the node-wise equi-M sets are nested, with ${\cal M}(z_3) \subseteq {\cal M}(z_2) \subseteq {\cal M}(z_1)$. The purpose of this systematic exploration is to identify the range of equi-M set geometries that can emerge within this relatively simple family of signed networks, and in particular to identify configurations that reproduce the geometric features previously observed in higher-dimensional networks.

Several interesting observations emerge from this classification. Since the first node is autonomous, its node-wise equi-M set coincides with the classical Mandelbrot set, providing a common geometric reference across all configurations. We note that some networks exhibit only one or two distinct contours, since symmetries in the inputs received by different nodes may result in identical dynamics along the critical orbit, and hence in identical node-wise equi-M sets. This phenomenon is closely related to what we termed ``synchronization'' in our previous work~\cite{radulescu2023synchronization}. The effects of coupling become apparent in the node-wise equi-M sets of the subsequent nodes, with the overall equi-M set determined by their intersection. In particular, in all four maximally connected feed-forward configurations, it is the third node that dictates the geometry of the network equi-M set. As the number of connections increases, we observe an increasing diversity of equi-M set geometries across the possible arrangements of positive and negative connections. It is particularly remarkable that such geometric complexity can emerge even in the complete absence of feedback. Moreover, increasing connectivity does not necessarily translate into a reduction in the size of the equi-M set or into an increase in its geometric complexity. In certain configurations, the effects of individual connections compensate for one another, recovering geometries characteristic of simpler architectures. Perhaps most importantly, even among networks with identical numbers of positive and negative connections, we observe substantial differences in the geometry of their equi-M sets. These observations suggest that the effects of signed connections cannot be understood in isolation, but depend crucially on their relative placement within the network architecture.

Within this classification, we choose to focus on the last four networks, a subfamily of maximally connected feed-forward configurations selected to investigate the effects of negative connections. In all four networks, the weight matrices are fully populated below the diagonal, so that each node receives input from all preceding nodes. By fixing a negative connection from the first to the second node, we preserve the connectivity and dynamics of the first two nodes while varying exclusively the combination of signs of the two afferent connections to the third node. Despite these minimal differences in connectivity, the four networks exhibit remarkably distinct equi-M set geometries, including differences in connectedness, in the shape of the main body, and in the number and location of cusp-like features. In particular, one of these configurations reproduces the left-oriented cusp previously observed in networks derived from functional connectome data. These four networks thus provide a particularly suitable framework for investigating how the number and placement of negative connection weights shape the emerging network dynamics, while preserving the underlying network topology. In the following section, we investigate analytically the mechanisms responsible for some of their distinctive geometric features.

\section{Comparative analysis of main equi-cardioids}

\noindent
We begin by introducing notation for the four configurations
selected above, according to the signs of the afferent
connections from nodes $z_1$ and $z_2$, respectively, to node
$z_3$. For each configuration, we give the corresponding
iterative equations and weight matrix
$A\in\mathbb{M}_{3\times3}$, together with a numerical
illustration of its equi-M set.

\begin{itemize}

\item ${\cal N}(-,+)$: the connection from $z_1$ to $z_3$ is negative, that from $z_2$ to $z_3$ is positive:

\begin{center}
\begin{minipage}{0.28\linewidth}
\includegraphics[width=0.82\textwidth]{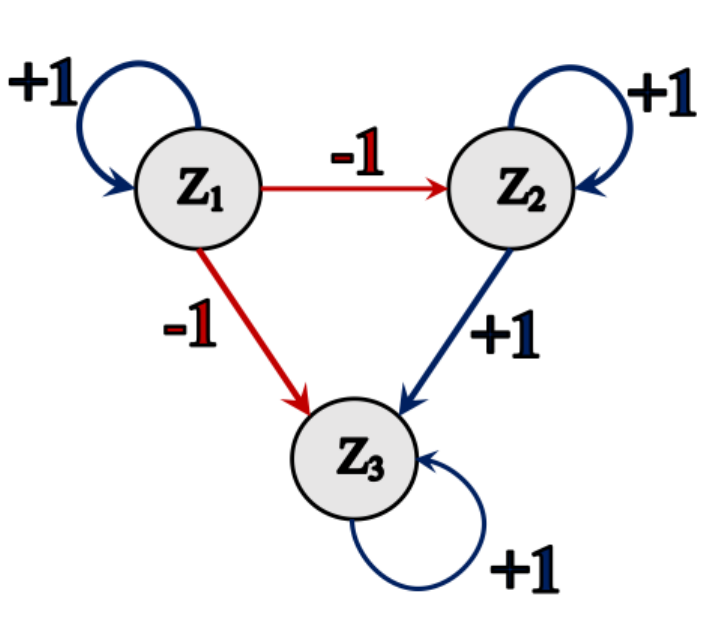}
\end{minipage}
\begin{minipage}{0.36\linewidth}
\begin{small}
$\ds A=\left(\begin{array}{rrr}
 1 & 0 & 0\\
-1 & 1 & 0\\
 -1 & 1 & 1
\end{array}\right)
$
\begin{eqnarray*}
z_1(n+1) &=& z_1^2+c\\
z_2(n+1) &=& (z_2-z_1)^2+c\\
z_3(n+1) &=& (-z_1+z_2+z_3)^2+c
\end{eqnarray*}
\end{small}
\end{minipage}
\begin{minipage}{0.3\linewidth}
\includegraphics[width=0.92\textwidth]{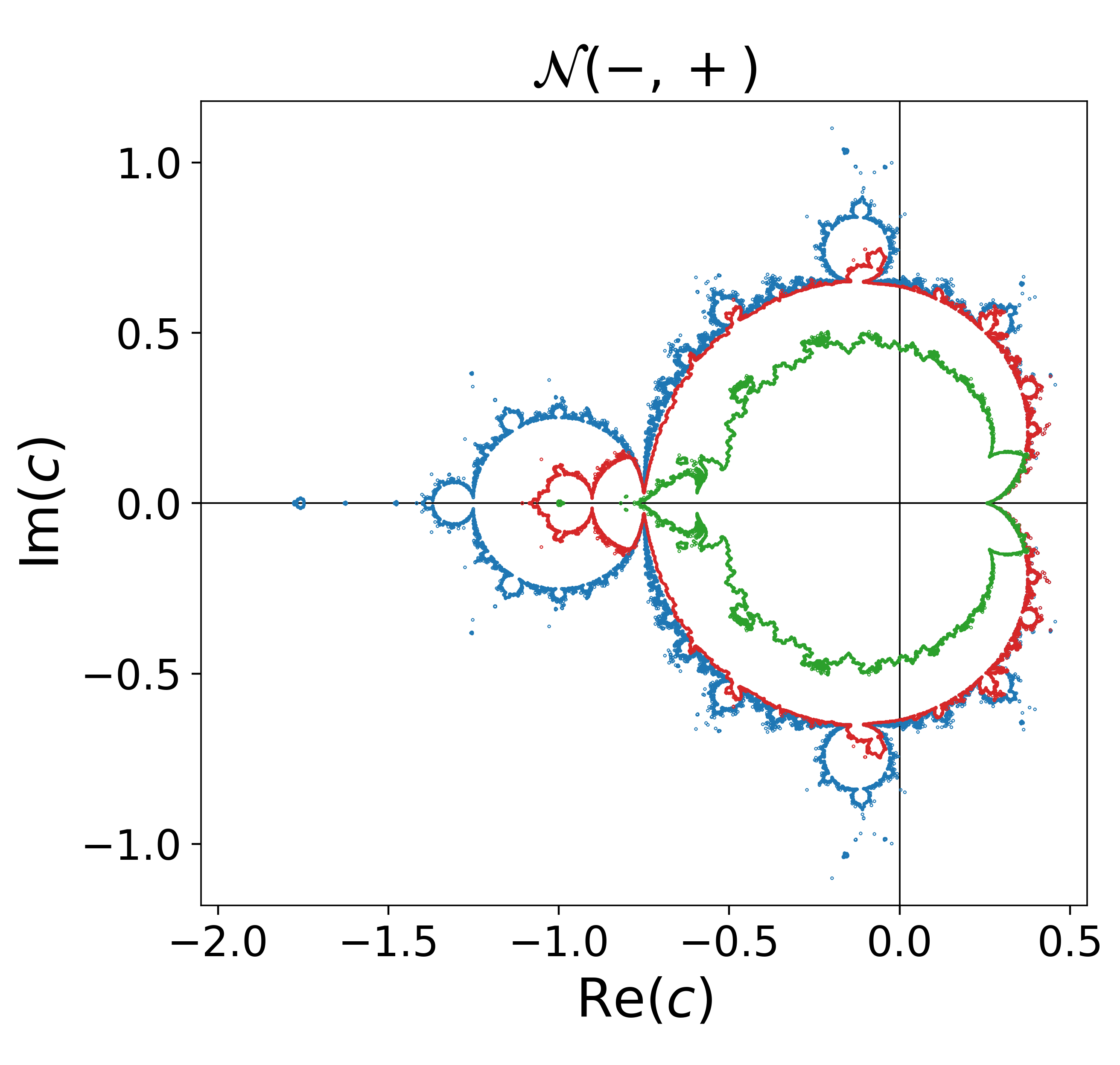}
\end{minipage}
\end{center}

\item ${\cal N}(+,-)$: the connection from $z_1$ to $z_3$ is positive, the connection from $z_2$ to $z_3$ is negative:

\begin{center}
\begin{minipage}{0.28\linewidth}
\includegraphics[width=0.82\textwidth]{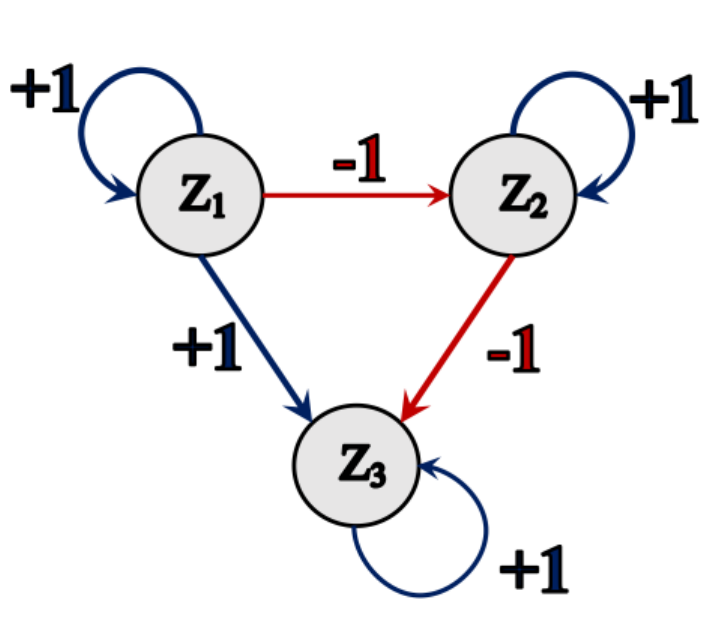}
\end{minipage}
\begin{minipage}{0.36\linewidth}
\begin{small}
$\ds A=\left(\begin{array}{rrr}
 1 & 0 & 0\\
-1 & 1 & 0\\
1 & -1 & 1
\end{array}\right)
$
\begin{eqnarray*}
z_1(n+1) &=& z_1^2+c\\
z_2(n+1) &=& (z_2-z_1)^2+c\\
z_3(n+1) &=& (z_1-z_2+z_3)^2+c
\end{eqnarray*}
\end{small}
\end{minipage}
\begin{minipage}{0.3\linewidth}
\includegraphics[width=0.92\textwidth]{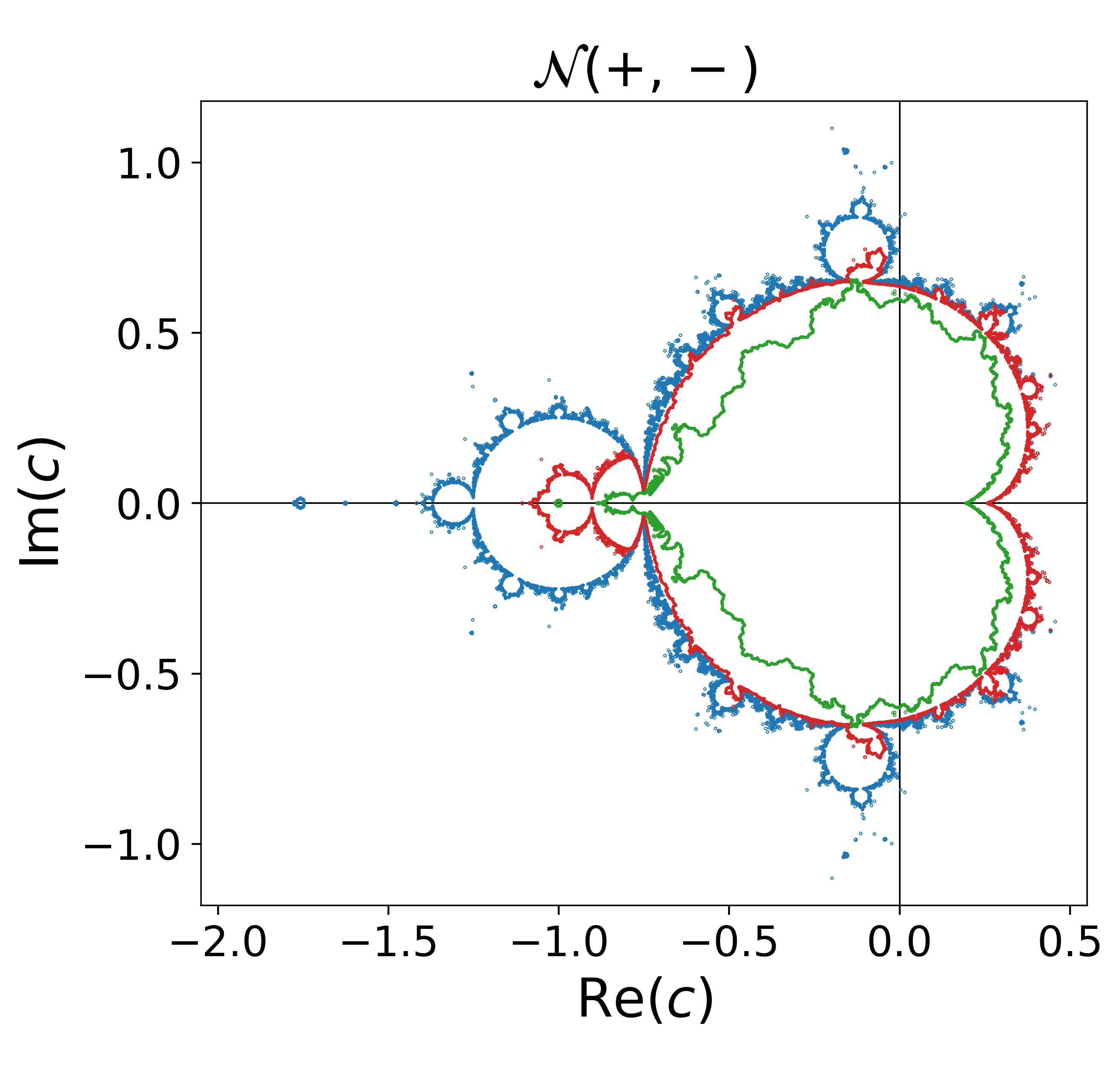}
\end{minipage}
\end{center}

\item ${\cal N}(+,+)$: both incoming connections to $z_3$
are positive:

\begin{center}
\begin{minipage}{0.28\linewidth}
\includegraphics[width=0.82\textwidth]{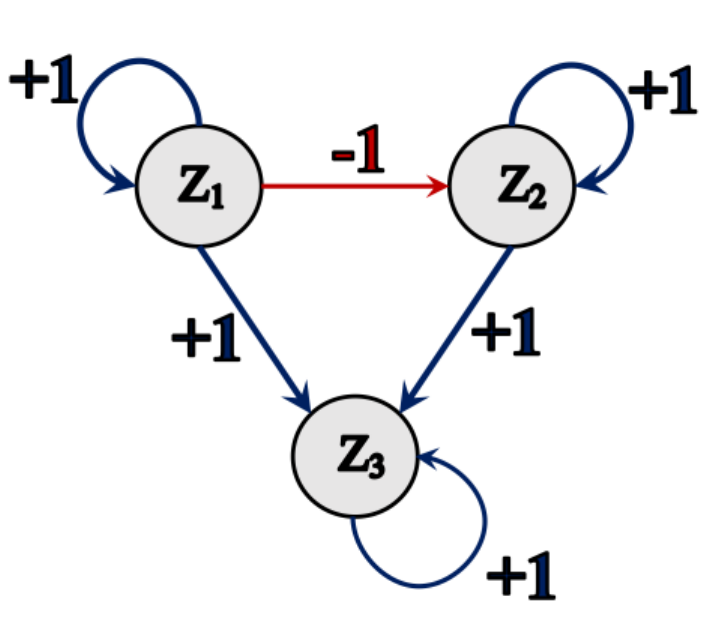}
\end{minipage}
\begin{minipage}{0.36\linewidth}
\begin{small}
$\ds A=\left(\begin{array}{rrr}
 1 & 0 & 0\\
-1 & 1 & 0\\
 1 & 1 & 1
\end{array}\right)
$
\begin{eqnarray*}
z_1(n+1) &=& z_1^2+c\\
z_2(n+1) &=& (z_2-z_1)^2+c\\
z_3(n+1) &=& (z_1+z_2+z_3)^2+c
\end{eqnarray*}
\end{small}
\end{minipage}
\begin{minipage}{0.3\linewidth}
\includegraphics[width=0.92\textwidth]{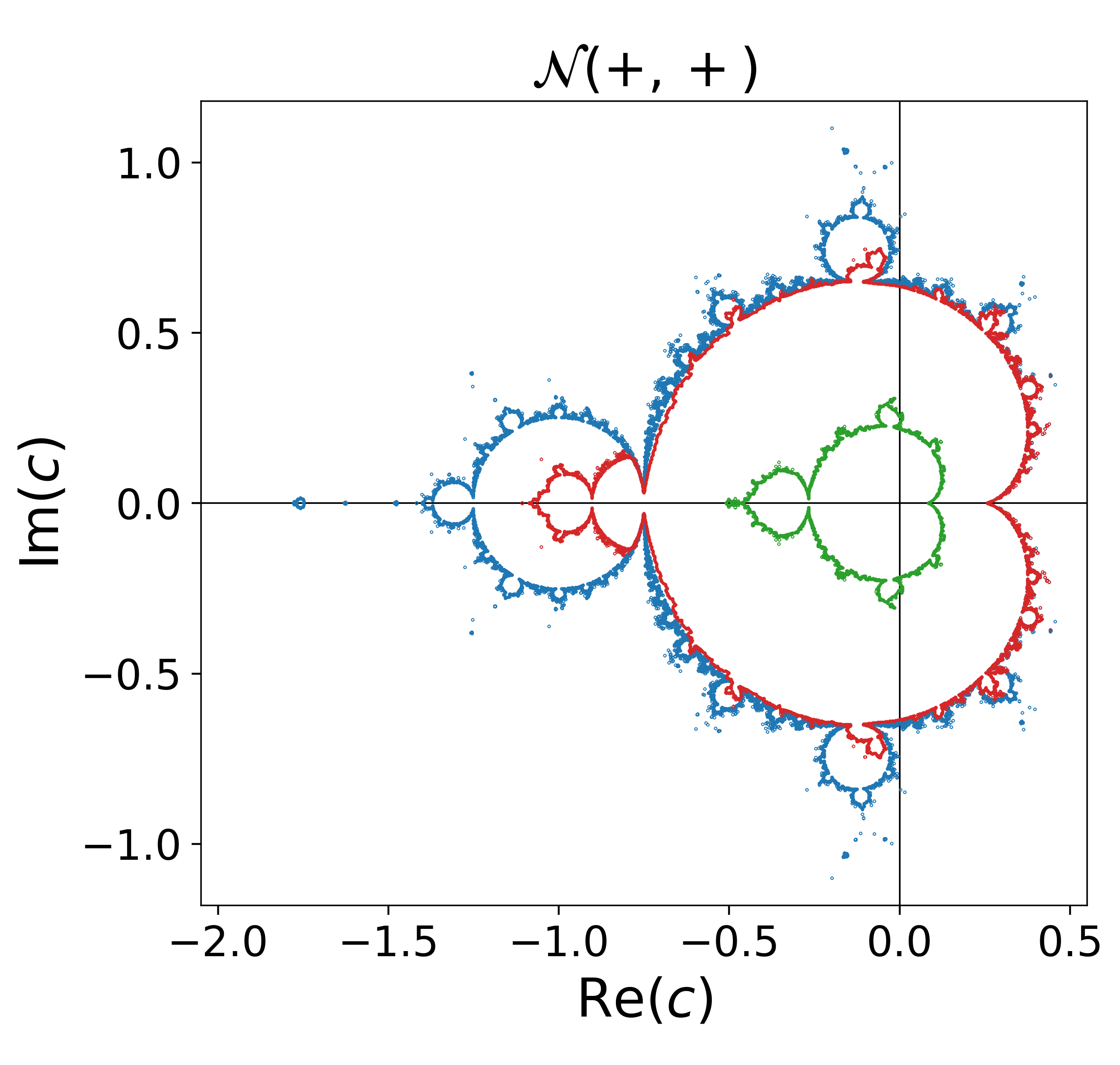}
\end{minipage}
\end{center}

\item ${\cal N}(-,-)$: both incoming connections to $z_3$
are negative:

\begin{center}
\begin{minipage}{0.28\linewidth}
\includegraphics[width=0.82\textwidth]{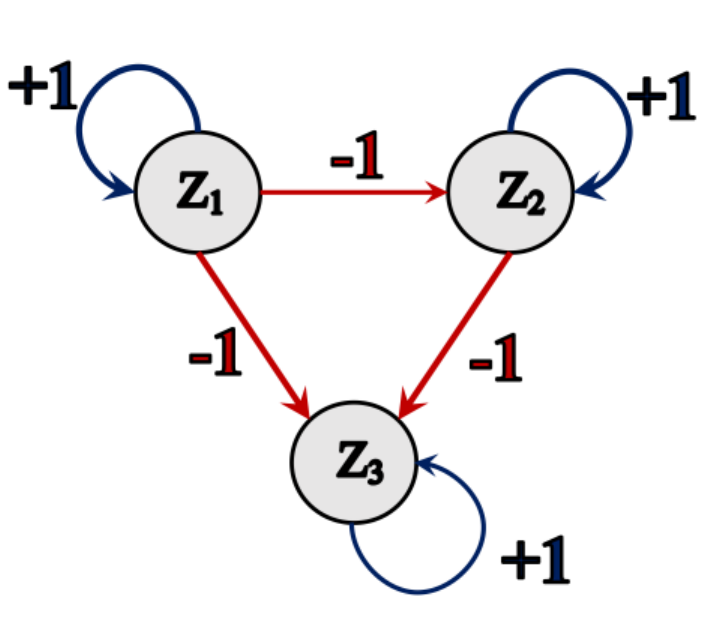}
\end{minipage}
\begin{minipage}{0.36\linewidth}
\begin{small}
$\ds A=\left(\begin{array}{rrr}
 1 & 0 & 0\\
-1 & 1 & 0\\
 -1 & -1 & 1
\end{array}\right)
$
\begin{eqnarray*}
z_1(n+1) &=& z_1^2+c\\
z_2(n+1) &=& (z_2-z_1)^2+c\\
z_3(n+1) &=& (-z_1-z_2+z_3)^2+c
\end{eqnarray*}
\end{small}
\end{minipage}
\begin{minipage}{0.3\linewidth}
\includegraphics[width=0.92\textwidth]{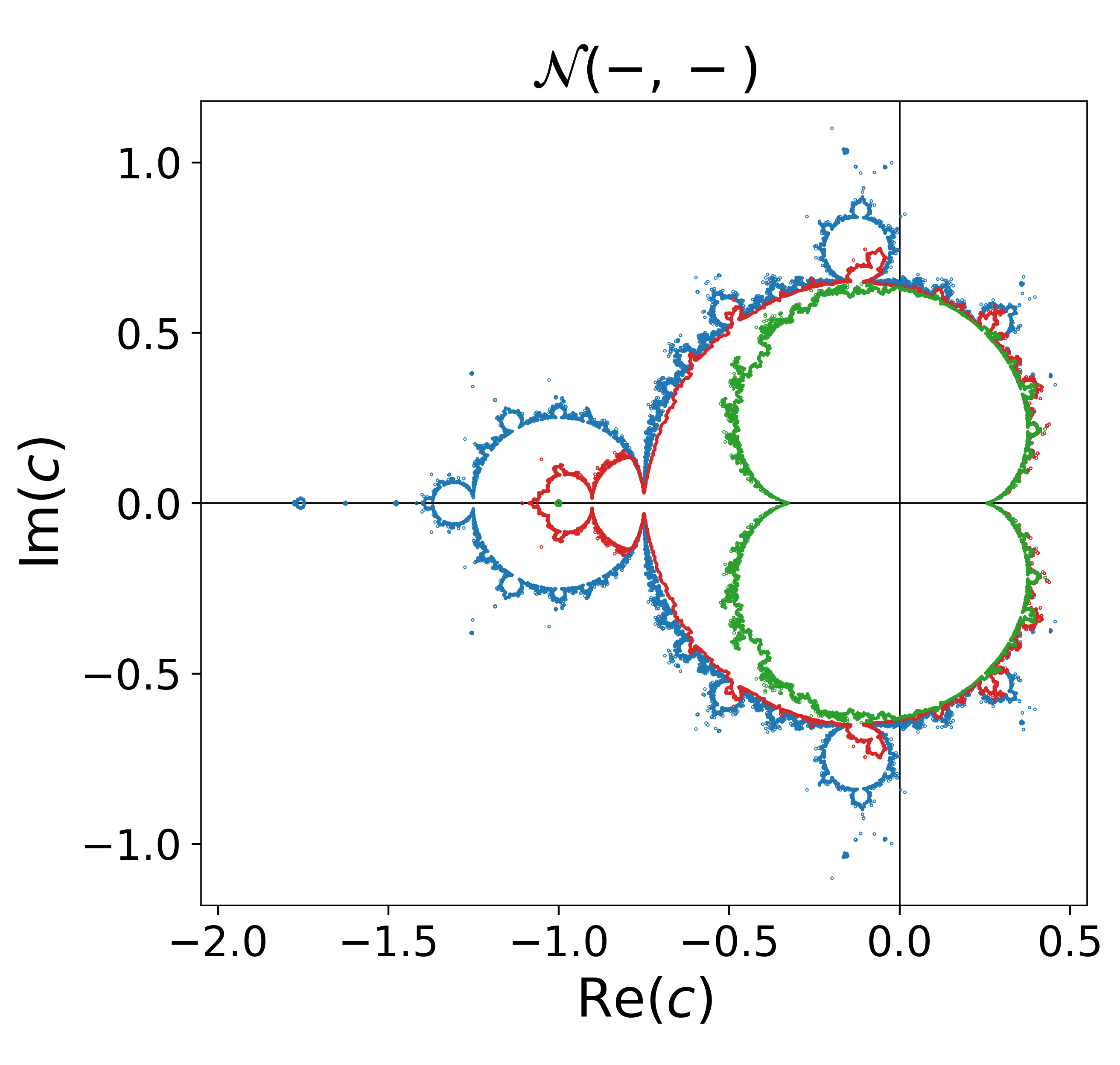}
\end{minipage}
\end{center}

\end{itemize}


There are several remarkable geometric features that distinguish
the equi-M sets of these four networks, particularly in terms of
their connectedness and the shape of their main bodies, including
the number and location of cusp-like features. These geometric
differences reflect, in turn, differences in the underlying
combinatorics of the network dynamics. A natural objective would
therefore be to identify and characterize the combinatorial
mechanisms responsible for each of these features. However, as
we have shown in our previous work, such an analysis can become
quite involved even in the case of two coupled nodes.

Here, we pursue a more modest objective, focusing instead on
the analytical characterization of the main equi-cardioid for
each of the four networks. In our previous work, we observed
that the boundary of the equi-M set follows the boundary of
the main equi-cardioid quite closely in the vicinity of the
main cusp. We are therefore interested in the extent to which
the geometry of the main equi-cardioid can be used to explain
and characterize the distinctive geometric features of the
equi-M set itself.

Of particular interest to us is the emergence of a cusp-like
feature on the negative real half-axis, giving the equi-M set
an ``inverted'' appearance, as previously observed in our
analysis of networks derived from functional connectome data.
We conjectured at the time that this feature was associated
with an appropriate number and arrangement of negative
connection weights, but were unable to reproduce it in
networks of two coupled nodes. Remarkably, the equi-M set of
${\cal N}(-,-)$ exhibits precisely this geometric feature.

By comparing the main equi-cardioid of ${\cal N}(-,-)$ with
those of the other three sign configurations, we aim to
identify the mechanism responsible for the emergence of this
additional cusp. More broadly, this comparative analysis
allows us to further investigate our earlier observation
that the geometry of network equi-M sets depends not only
on the number of negative connections, but also, crucially,
on their placement within the network architecture.

\subsection{Analysis of the main cardioid for ${\cal N}(-,+)$}

To begin with, we aim to simplify computations by making the change of variables $u=z_1$, $v=z_2-z_1$, $w=z_3-z_1+z_2$. Then the boundary of the cardioid is composed of the union of three pieces, defined as follows:
$$B_1 \colon \quad |u|=\frac{1}{2}, \: |v| \leq \frac{1}{2}, \: |w| \leq \frac{1}{2}$$
$$B_2 \colon \quad |u| \leq \frac{1}{2}, \: |v| = \frac{1}{2}, \: |w| \leq \frac{1}{2}$$
$$B_3 \colon \quad |u| \leq \frac{1}{2}, \: |v| \leq \frac{1}{2}, \: |w| = \frac{1}{2}$$

\noindent Note that the three boundary pieces are not set up to be disjoint. We deliberately include their intersection points in each of the corresponding pieces, in order to investigate how the different boundary arcs come together and characterize the geometry at their junctions.
The fixed points are given by 
\begin{eqnarray}
&&c^* = u^*-{u^*}^2\\
&&v^{*^2}-v^*=u^{*^2}\\
&&w^{*^2}-w^*=u^*-u-v^*
\end{eqnarray}

\noindent In the following, we will drop the $^*$ notation for the fixed point, in order to simplify notation.\\

\noindent \fbox{{\bf Computation of $B_1$.}} Since $|u|=\frac{1}{2}$ along $B_1$, let $u=\frac{1}{2}e^{i\theta}$, with $\theta$ restricted for now to $[0,\pi]$ by symmetry. Additional constraints on the parametrization angle will come from the two inequalities that characterize $B_1$. It follows that $\ds c=\frac{1}{4}e^{i \theta}(2-e^{i \theta})$ and $\ds v_{\pm}=\frac{1 \pm \sqrt{1+e^{2i\theta}}}{2} = \frac{1 \pm \sqrt{2\cos \theta e^{i\theta}}}{2}$, where by convention the radical represents the  principal branch (with real part $\geq 0$). As shown below, $|v_{+}|>\frac{1}{2}$ and $|v_{-}| \leq \frac{1}{2}$ (with the two branches coinciding at $v=\frac{1}{2}$, for $\theta = \frac{\pi}{2}$), making only the $v_{-}$ branch admissible along $B_1$. For further computing the restrictions on $\theta$ coming from the second and third condition in $B_1$, we distinguish two cases.\\

\noindent {\bf Case 1: $\ds 0 \leq \theta \leq \frac{\pi}{2}$.} For simplicity, call $x = \cos \theta \in [0,1]$. Then $\sin \theta = \sqrt{1-x^2}$ and $\cos \frac{\theta}{2} = \sqrt{\frac{x+1}{2}}$, $\sin \frac{\theta}{2} = \sqrt{\frac{1-x}{2}}$ and $2u = x+i\sqrt{1-x^2}$. Subsequently:

\begin{eqnarray*}
4|v_{+}|^2 &=& \left|1+\sqrt{2\cos \theta} \left( \cos \frac{\theta}{2} + i \sin \frac{\theta}{2} \right) \right|^2 = 1+2x+2\sqrt{x(x+1)} \geq 1\\
4|v_{-}|^2 &=& \left|1-\sqrt{2\cos \theta} \left( \cos \frac{\theta}{2} + i \sin \frac{\theta}{2} \right) \right|^2 = 1+2x-2\sqrt{x(x+1)} \leq 1\\
\end{eqnarray*}

\noindent with equality when $x=0$, i.e. $\theta=\frac{\pi}{2}$. Hence in this case $v=v_{-}$ defines the only admissible branch for $B_1$, for the entire interval $0 \leq \theta \leq \frac{\pi}{2}$:
\begin{equation*}
2v = 1-\sqrt{x(x+1)}- i\sqrt{x(1-x)}   
\end{equation*}

We now look for restrictions on $\theta$ coming from the third conditions for $B_1$. From the third fixed point equation
$$w_{\pm} = \frac{1 \pm \sqrt{1+4u^2-4u-4v}}{2}$$

\noindent where again the root considers the principle branch, wich positive real part. It can be easily shown that $2|w_{+}| \geq 1$ for $\theta \in [0,\pi/2]$, with equality when the branches coincide. Hence the only candidate for an admissible branch is $w=w_{-}$. One can compute first the discriminant $\Delta$, introducing $s=\sqrt{x(x+1)}-x$ to further simplify the implicit expressions for further computations:
\begin{eqnarray*}
\text{Re}(\Delta) &=& \text{Re}(1+4u^2-4u-4v) = 2[x^2-x-1+\sqrt{x(x+1)}] = 2[x^2-1+s]\\
\text{Im}(\Delta) &=& \text{Im}(1+4u^2-4u-4v) = 2[(x-1)\sqrt{1-x^2}+\sqrt{x(1-x)}] = 2\sqrt{\frac{1-x}{1+x}}[x^2+x-1+s]\\
\end{eqnarray*}

\noindent Subsequently, one can calculate: 
$$|\Delta| = 2\sqrt{2-2x+x^2-2s(2-x)}$$

$$\text{Re}\sqrt{\Delta} = \sqrt{\frac{|\Delta|+\text{Re} \Delta}{2}}$$

\noindent Hence
\begin{eqnarray*}
4|w_{-}|^2 = |1-\sqrt{\Delta}|^2 = 1+|\Delta|-2\text{Re}\sqrt{\Delta} \leq 1 \: \Longleftrightarrow \: |\Delta| \leq 2\text{Re}\sqrt{\Delta} \:
\Longleftrightarrow \: |\Delta|^2 \leq 2(|\Delta|+\text{Re} \Delta)
\end{eqnarray*}

\noindent In terms of $x$ and $s$, this is equivalent to

$$3-2x-s(5-2x) < \sqrt{2-2x+x^2-2s(2-x)}$$

\noindent The only constraint occurs if the left side is positive, and then, after squaring and substituting $x=\frac{s^2}{1-2s} \in [0,1]$, the inequality can be rewritten in terms of $s$ in the corresponding domain $[0,\sqrt{2}-1]$ as simply:
$$P(s) = 2s^5+17s^4+20s^3-67s^2+40s-7 \geq 0$$

\noindent Without explicitly computing the roots of $P$ numerically, one can easily notice that
$$P''(s) = 40s^3+204s^2+120s-134<0 \text{ for all } s \in [0,\sqrt{2}-1]$$

\noindent because $P''$ is increasing and $P''(1/2)<0$. Since $P$ is strictly concave down and at the endpoints $P(0)<0$ and $P(\sqrt{2}-1)>0$, it follows that there is a unique root $s_0 \in (0,\sqrt{2}-1)$, so that:
\begin{itemize}
\item $P(s_0)=0$;
\item $P(s)<0$ for $0 \leq s < s_0$;
\item $P(s)>0$ for $s_0<s \leq \sqrt{2}-1$.
\end{itemize}

\noindent In addition, notice that, since $P$ is strictly concave down, we have 
\begin{equation}
P'(s_0)> \frac{P(\sqrt{2}-1)-P(s_0)}{\sqrt{2}-1-s_0} >0
\end{equation}

\noindent Going back, we have that $$|w_{-}|\leq \frac{1}{2} \: \Longleftrightarrow \: s \geq s_0 \: \Longleftrightarrow \: 0 \leq \theta \leq \cos^{-1} \left(\frac{s_0^2}{1-2s_0} \right)$$ 

\noindent In conclusion, if we call $\ds \theta_0=\cos^{-1} \left( \frac{s_0^2}{1-2s_0} \right) \in [0,\pi/2]$ for convenience, the boundary of the main cardioid is 
the same as that of the cardioid for the classical Mandelbrot set, given by $c = \frac{1}{4}e^{i\theta}(2-e^{i\theta})$, for $\theta \in [0,\theta_0]$. This concludes Case 1.\\

\noindent {\bf Case 2: $\ds \frac{\pi}{2} < \theta \leq \pi$.} As before, $u =\frac{1}{2}e^{i\theta}$, and $\ds v_{\pm} = \frac{1 \pm \sqrt{1+e^{2i\theta}}}{2}$. The radical principal branch (with nonnegative real part) is $\sqrt{1+e^{2i\theta}} = \sqrt{-2\cos\theta}e^{i(\theta-\pi)/2}=\sqrt{y(1+y)} - i\sqrt{y(1-y)}$, where $y = -\cos \theta \in [0,1]$. With this notation, one can easily show as before that the only admissible branch is:
$$v_{-} = \frac{1-\sqrt{y(1+y)}+i\sqrt{y(1-y)}}{2}$$

\noindent Since the stability condition for $w_{-}$ is the same as in Case 1, we want to calculate $\Delta = 1+4u^2-4u-4v$. In this case, calling again $t=\sqrt{y(1+y)}-y$ we have:
\begin{eqnarray*}
\text{Re}(\Delta) &=& = 2[y^2+y-1+\sqrt{y(1+y)}] = 2\left[y^2+2y-1+t\right]\\
\text{Im}(\Delta) &=& = 2[-(1+y)\sqrt{1-y^2}-\sqrt{y(1-y)}]= -2\sqrt{\frac{1-y}{1+y}}
\left[y^2+3y+1+t\right]\\
\end{eqnarray*}

\noindent Then $|\Delta|^2 = 4[2+2y+y^2+2yt]$, and the condition $\ds |\Delta| \leq 2\text{Re} \sqrt{\Delta}$ becomes:
$$3+(2y-1)t \leq \sqrt{2+2y+y^2+2yt}$$

\noindent which has no solutions, since the left side is $\ds >\frac{5}{2}$ and the right side is $\ds <\frac{5}{2}$ for $0 \leq y \leq 1$. \\

\noindent In conclusion, there is no additional part of the boundary resulting from Case 2 (corresponding to the second quadrant for $\theta$). The only contribution of $B_1$ to the boundary of the main cardioid is the piece of the traditional Mandelbrot cardioid, for $0 \leq \theta \leq \theta_0$ and the conjugate symmetric arc. We note that this piece includes the cusp of the traditional cardioid, situated on the real axis at $c=0.25$, corresponding to $\theta=0$.\\

\noindent \fbox{{\bf Computation of $B_2$.}} This piece of the boundary corresponds to $|u| \leq \frac{1}{2}$ and $|v|=\frac{1}{2}$. Since $v^2-v=u^2$, we can write that
$$|u|^2 = |v(1-v)| \geq \frac{1}{2}(1-|v|)=\frac{1}{4} $$
\noindent But, since $|u|\leq \frac{1}{2}$, this is possible only if $|u|=\frac{1}{2}$ and $v=\frac{1}{2}$. This could occurs only if $u=\pm \frac{i}{2}$, corresponding to $\theta = \frac{\pi}{2}$, which we have already shown is not part of $B_1$. Hence $B_2$ is empty.\\

\noindent \fbox{{\bf Computation of $B_3$.}} Since along $B_3$ we have $|w|=\frac{1}{2}$, we call $w=\frac{1}{2}e^{i\varphi}$, with $\varphi \in  [0,\pi]$ (accounting for conjugation symmetry). Since $|u| \leq \frac{1}{2}$, the admissible branch with $|v| \leq \frac{1}{2}$ is again $\ds v_{-} = \frac{1-\sqrt{1+4u^2}}{2}$, where the radical designates the principal branch.  Using the first equation, we have:
$$v=u^2-u+\frac{1}{2}e^{i\varphi}-\frac{1}{4}e^{2i\varphi} = \frac{1-\sqrt{1+4u^2}}{2}$$

\noindent Notice first that the equation is equivalent to $v+c=\frac{1}{2}e^{i\varphi}-\frac{1}{4}e^{2i\varphi}$, hence $v+c$ is tracing the classical main Mandelbrot cardioid. However, our goal is to solve for $u$ and found the domain for $\phi$ that corresponds to $|u| \leq \frac{1}{2}$. Then the arc of the cardioid boundary corresponding to $B_3$ is given by $c(\varphi)=u(\varphi)-u^2(\varphi)$ on the domain we establish for the angular parameter. Since direct computations are complicated, we will aim to establish where (for what $\phi$) such solutions exist, how many there are, and describe the transitions between different branches -- without necessarily describing them explicitly. To do so, we call
$$F(u) = u-u^2+\frac{1-\sqrt{1+4u^2}}{2} \quad \text{ and } \quad q(\varphi)=\frac{1}{2}e^{i\varphi}-\frac{1}{4}e^{2i\varphi}$$ 
\noindent For a fixed $\varphi$, we are looking for solutions of:
$$F(u) = q(\varphi)$$ 
\noindent in the closed disk $|u| \leq \frac{1}{2}$. Notice that $F(u)$ is holomorphic inside the open disk $D=\{ u \in \mathbb{C}, |u|<\frac{1}{2} \}$, with derivative on $D$ given by
$$F'(u) = 1-2u-\frac{2u}{\sqrt{1+4u^2}}$$
\noindent $F$ is continuous on $\overline{D}$, but not holomorphic at $u=\pm\frac{i}{2}$. 

We are planning to use the Argument Principle for $F$ on $D$, so we would like to first establish for what values of $\varphi$ the equation $F(u)-q(\varphi)=0$ has roots on $\partial D$. On this boundary, since we are also on $B_3$, we would have $|u|=\frac{1}{2}$, $|w|=\frac{1}{2}$ and $|v| \leq \frac{1}{2}$. From the computation of $B_1$, we know that this only happens at the two endpoints $u_0=\frac{1}{2}e^{\pm i\theta_0}$, for a unique $\theta_0$ found in $\left( 0,\frac{\pi}{2} \right)$. For this $\theta=\theta_0$, notice that we also have $\ds w_0=\frac{1-\sqrt{\Delta_0}}{2}$, where $\Delta_0=1+4u_0^2-4u_0-4v(u_0)$. There will be a value of $\varphi=\varphi_0 \in [0,\pi]$ such that 
$$2w=e^{\pm i \varphi_0} = 1-\sqrt{\Delta_0}$$
\noindent Hence $$ \cos \varphi_0 = \text{Re}(1-\sqrt{\Delta_0}) = 1-\text{Re}(\sqrt{\Delta_0})$$

\noindent Then,  for any $\varphi \in [0,\pi]$, $\varphi \neq \varphi_0$, we can apply the Argument Principle for $F(u)-q(\varphi)$, since $F(u)-q(\varphi)$ is holomorphic inside $D$, and nonzero on $\partial D$. From the theorem it follows that, for any such $\varphi$, the number of zeros $N(\varphi)$ of the function in $D$ (counted with multiplicity) is given by the winding number 
$$N(\varphi) = \frac{1}{2i\pi} \oint_{|u|=r} \frac{F'(u)}{F(u)-q(\varphi}$$
\noindent where $r<\frac{1}{2}$ large enough such that $D_r$ contains all the zeros of $F(u)-q(\varphi)$. We do not aim to compute the integral directly. Instead, we will use the subsequent fact that $N(\varphi)$ can only change is a zero crosses $\partial D$, hence is remains constant for $0\leq \varphi<\varphi_0$ and on $\varphi_0<\varphi\leq \pi$. Hence in order to count the number of solutions branches for each $\varphi$, one only needs to compute $N(0)$ and $N(\pi)$.

To obtain both of these values, it is convenient to rewrite 
$$F(u)=u-u^2+\frac{1-\sqrt{1+4u^2}}{2} = u-3u^2+\frac{2u^2\sqrt{1+4u^2}}{1+\sqrt{1+4u^2}}$$
\noindent Then 
$$G(u) = F(u)-q(\varphi) = Q(u) + \xi(u)$$
\noindent where
$$Q(u)=u-3u^2-q(\varphi) \quad \text{ and } \quad \xi(u) = \frac{2u^2\sqrt{1+4u^2}}{1+\sqrt{1+4u^2}}$$
\noindent Notice that, in $\overline{D}$ we have $|u|\leq \frac{1}{2}$, hence $|1+4u^2| \leq 1+4|u|^2 \leq 2$. Considering again the principal branch of the radical, we have:
$$
|1+\sqrt{1+4u^2}|^2 = 1+|1+4u^2|+2\text{Re}\sqrt{1+4u^2} > \frac{3}{2}|1+4u^2|$$
\noindent Hence for all $\varphi \in [0,\pi]$ we have 
$$|\xi(u)|^2 \leq \frac{4|u^4(1+4u^2)|}{|1+\sqrt{1+4u^2}|^2} < \frac{4}{16} \cdot \frac{2}{3} =\frac{1}{6}$$

\noindent $\bullet$ When $\varphi=0$, we have $q(0)=\frac{1}{4}$ and $Q(u)=u-3u^2-\frac{1}{4}$. On the boundary $\partial D$, we write $u=\frac{1}{2}e^{i\theta}$, and obtain
$$|Q(u)|^2 = \left| \frac{1}{2} -\frac{3}{4}e^{i\theta}-\frac{1}{4}e^{-i\theta}\right|^2=\frac{3}{4} \left( \cos \theta -\frac{2}{3} \right)^2 +\frac{1}{6} \geq \frac{1}{6} > |\xi(u)|^2$$
\noindent In addition, $Q(u)$ has two roots: $u_{\pm} = \frac{1\pm i\sqrt{2}}{6}$, both inside $D$. Since the inequality is strict on $\partial D$, by
continuity it also holds on circles of radius $r<1/2$
sufficiently close to $1/2$, where we can apply Rouch\'{e}'s Theorem. From the theorem, it follows that $G = Q+\xi$ also has two root in $D$. In conclusion, $N(0)=2$, and $B_3$ has two branches for $\varphi \in [0,\varphi_0)$ and for the symmetric arc. \\

\noindent $\bullet$ When $\varphi=\pi$, we have $q(\pi)=-\frac{3}{4}$ and $Q(u)=u-3u^2+\frac{3}{4}$. Then on the boundary of $D$
$$|Q(u)|^2 = \left| \frac{1}{2} -\frac{3}{4}e^{i\theta}+\frac{3}{4}e^{-i\theta}\right|^2= \frac{1}{4} + \frac{9}{4}\sin^2 \theta \geq \frac{1}{4}$$
\noindent Hence again $|Q(u)|>|\xi(u)|$ on $\partial D$. In addition, $Q$ has two roots $u_{\pm} = \frac{1\pm\sqrt{10}}{6}$, only one of which is in $D$. By Rouch\'{e}'s Theorem, it follows that $G$ also has one root in $D$. In conclusion, the winding number at $\varphi=\pi$ is $N(\pi)=1$, resulting into only one branch of $B_3$ for $\varphi \in (\varphi_0,\pi]$ and for the symmetric arc.

\begin{figure}[h!]
\begin{center}
\includegraphics[width=0.48\textwidth]{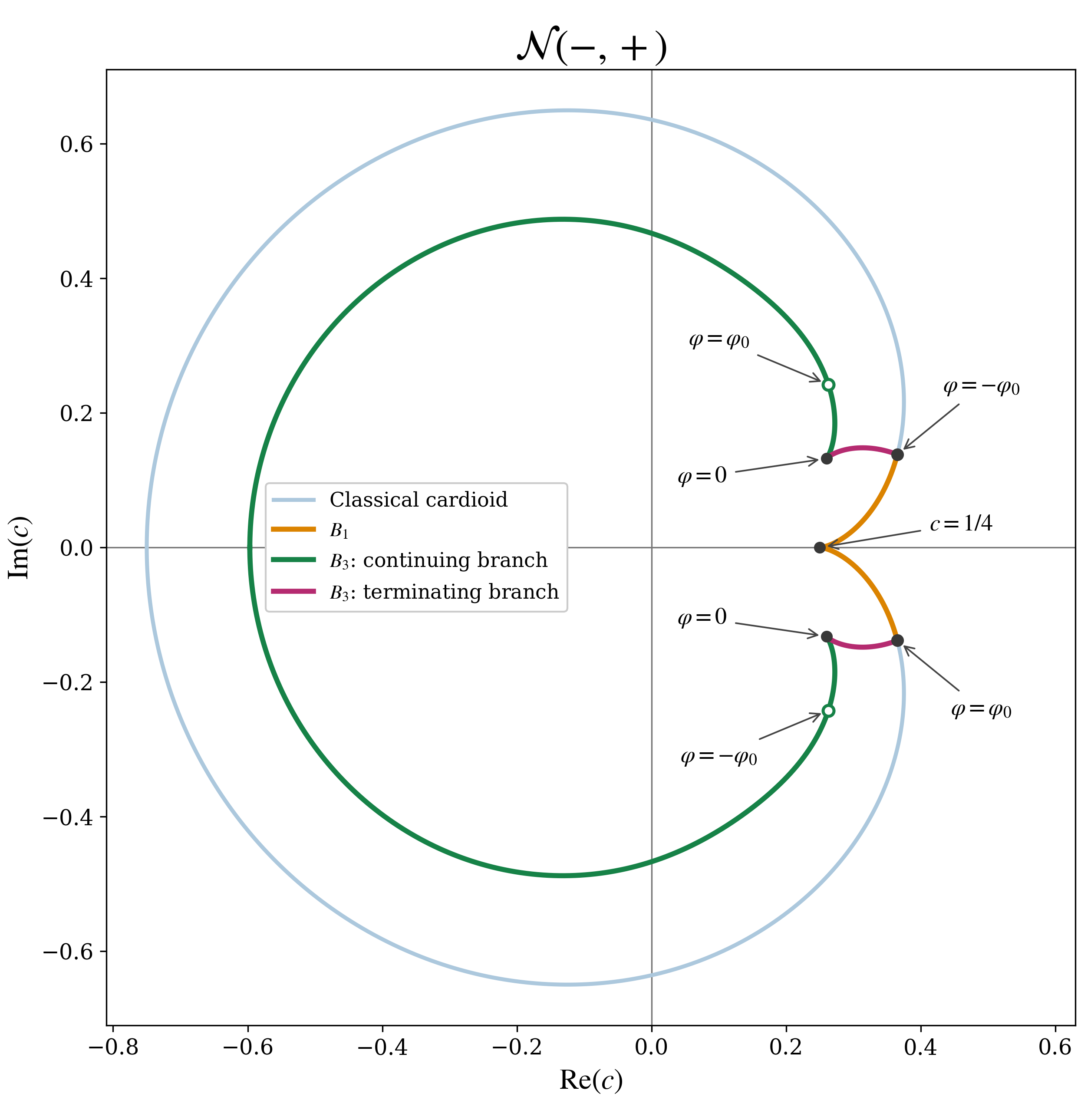}  
\caption{\small \emph{{\bf Boundary of the main cardioid for the network ${\cal N}(-,+)$.} The figure differentiates by color the portions of the boundary corresponding to $B_1$ and to the different branches of $B_3$, together with their points of merging.}}
\label{main_cardio_minus_plus}
\end{center}
\end{figure}

\vspace{3mm}
\noindent Figure~\ref{main_cardio_minus_plus} illustrates the main cardioid boundary pieces corresponding to both $B_1$ and $B_3$, including their joints/transitions, as described so far. The $B_1$ curve (in yellow) corresponds to the portion $-\theta_0<\theta<\theta_0$ of the classical Mandelbrot cardioid (showed in blue for comparison), including its cusp point at $\theta=0$. The $B_3$ curve picks up symmetrically at $\theta=\pm \theta_0$, i.e. $\varphi=\mp \varphi_0$ (in red, we will call this ``terminating branch''). It collides at $\varphi=0$ with the other branch of $B_3$, which survives symmetrically past $\varphi=\pm \varphi_0$ until $\varphi=\pi$ (in green, we will call this continuing branch''). One of the most important features that we aimed to identify along the boundary of the main cardioid is cusp points (since they are likely to be reflected in the shape of the corresponding equi-M set). The figure suggests candidates for cusp points along $B_3$ at the transition between its terminating and continuing branches ($\varphi= 0$) and at the joint with $B_1$ ($\varphi=\pm \varphi_0$).\\

\noindent \fbox{\bf Locating cusps on $B_3$.} We are looking for singularities on the curve $F(u(\varphi))=q(\varphi)$, for $\varphi \in [0,\pi]$. Recall that $c(\varphi)=u(\varphi)-u^2(\varphi)$, hence $c'(\varphi)=u'(\varphi)(1-2u)$. Since $F'(u(\varphi))u'(\varphi)=q'(\varphi)$, it follows that
$$F'(u)c'(\varphi) = (1-2u)q'(\varphi)$$
\noindent We want to establish first that $F'(u) \neq 0$ on $B_3$. Indeed, if $F'(u)=0$ then $\ds 2u = \frac{\sqrt{1+4u^2}}{1+\sqrt{1+4u^2}}$. On the boundary $\partial D$, we have $|2u|=1$, hence 
$$\left | \frac{\sqrt{1+4u^2}}{1+\sqrt{1+4u^2}} \right | < 1 =|2u|$$
\noindent By Rouch\'{e}'s Theorem, $F'(u)$ has exactly one root inside $D$. By conjugate symmetry, the root has to be real. If this root $u$ were on $B_3$, then $q(\varphi)=F(u)$ would also be real, implying that $\varphi=0$ or $\varphi=\pi$. However, $F(u)-q(0)$ has nonreal roots, and $F(u)-q(\pi)$ has a simple root. In conclusion, $F'(u)$ has no zeros on $B_3$, and we can write that, on $B_3$:
$$c'(\varphi) = \frac{(1-2u)q'(\varphi)}{F'(u)}$$
\noindent We will identify the cusp candidates by setting $c'(\varphi)=0$, then verify transversality conditions. There are two possibilities that would make $c'(\varphi)=0$: $u=\frac{1}{2}$ and $q'(\varphi)=0$. Note that, when $u=\frac{1}{2}$, we have $\theta=0$ and $v=\frac{1-\sqrt{2}}{2}$. Hence $w^2-w = u^2-u-v=\frac{2\sqrt{2}-3}{4}$, with and admissible root $w_- \in [0,\frac{1}{2}$ (not on $B_3$). Hence we must have 
$$q'(\varphi)=\frac{i}{2}e^{i\varphi}(1-e^{i\varphi})=0$$
\noindent corresponding to $\varphi=0$. The only candidate for a cusp along $B_3$ is at the joint between the terminating and continuing branches, where $u$ satisfies $F(u)=\frac{1}{4}$ (resulting in two complex conjugate solutions $u^*$ and $\overline{u^*}$, and corresponding parameter values $c(u^*)$ and $c(\overline{u^*})$). To check that this is indeed a cusp, we check transversality by showing that $c''(0) \neq 0$ and that $c''(0)$ and $c'''(0)$ are linearly independent.

We can easily compute $c''(0)$ and $c'''(0)$ by differentiating $F(u(\varphi))$ three times and using the fact that $u'(0)=0$. We get that 
$$c''(0)=(1-2u(0))u''(0)=\frac{1-2u(0)}{F'(u(0))}q''(0) \neq 0$$
$$c'''(0)=(1-2u(0))u'''(0)=\frac{1-2u(0)}{F'(u(0))}q'''(0)$$
This establishes that $\frac{c'''(0)}{c''(0)}=\frac{q'''(0)}{q''(0)}=3i$, hence the two quantities are orthogonal. These conditions confirm that $\varphi=0$ corresponds indeed to a cusp point, which is the only cusp on $B_3$ (via the conjugate symmetry).\\

\noindent \fbox{\bf Transversality at $B_1 \cap B_3$.} Finally, we want to document that the two arcs $B_1$ and $B_3$ are transversal at their joints $\varphi=\pm \varphi_0$. Note that $\frac{d|w|}{d \varphi}=0$ along $B_3$ (because $|w|$ is constant along $B_3$). We only need to show that $\left. \frac{d|w|}{d \theta} \right |_{\theta=\theta_0} \neq 0$.

Suppose, by contradiction, that $\left. \frac{d|w|}{d \theta} \right |_{\theta=\theta_0} = 0$. Then $\left. \frac{d|w|^2}{d \theta} \right |_{\theta=\theta_0} = 0$.

Since along $B_1$ we have
$$4|w|^2-1=|\Delta|-2\text{Re}\sqrt{\Delta}$$
and since $|w|=1/2$ at the intersection, both the expression $|\Delta|-2\text{Re}\sqrt{\Delta}$ and its derivative with respect to $s$ must vanish at $s_0$. Then the same must hold for the difference of the squares
$$
|\Delta|^2-4(\text{Re}\sqrt{\Delta})^2=|\Delta|^2-2(|\Delta|+\text{Re}\Delta).
$$
Equivalently, the expression
$$
\frac{|\Delta|^2}{4}-\frac{\text{Re}\Delta}{2}-\frac{|\Delta|}{2}
$$
and its derivative must vanish at $s_0$. Applying the same argument once again, we obtain that the expression
$$
\frac{|\Delta|^2}{4}-\left(\frac{|\Delta|^2}{4}-\frac{\text{Re}\Delta}{2}\right)^2=\frac{P(s)}{1-2s}
$$
and its derivative must also vanish at $s_0$. However, since $P(s_0)=0$, we have
$$
\left.\frac{d}{ds}\left(\frac{P(s)}{1-2s}\right)\right|_{s=s_0}=\frac{P'(s_0)}{1-2s_0}>0,
$$
which is a contradiction. Hence
$$
\left.\frac{d|w|^2}{ds}\right|_{s=s_0}\neq 0.
$$
Moreover, since $s'(\theta_0)\neq 0$, it follows that
$$
\left.\frac{d|w|^2}{d\theta}\right|_{\theta=\theta_0}=\left.\frac{d|w|^2}{ds}\right|_{s=s_0} \cdot s'(\theta_0)\neq 0.
$$
Since $|w|^2$ is constant along $B_3$, the tangent vectors to the two boundary pieces at their intersection must be linearly independent over $\mathbb{R}$ in the $w$-plane. 

By local conformality of the transformation from the $w$-plane to the $c$-plane at the intersection, transversality is preserved in the parameter plane. In particular, we can note that at $\varphi=\pi$, the derivative $c'(\pi)$ is purely imaginary and nonzero, so that the two conjugate arcs of $B_3$ join smoothly along the negative real axis, with a vertical tangent, as the figure illustrates.

\subsection{Analysis of the main cardioid for ${\cal N}(+,+)$}

Making the change of variables $u=z_1$, $v=z_2-z_1$, $w=z_3+z_1+z_2$, we obtain the fixed point equations: $c=u-u^2$, $v^2-v=u^2$, $w^2-w=u^2-3u-v$. Notice that the first two equations are identical to those obtained for ${\cal N}(-,+)$, allowing us to use some of the results established in the previous section.\\

\noindent \fbox{\bf Computation of $B_1$ and $B_2$.} Along $B_1$, we have $|u|=\frac{1}{2}$, $|v|\leq \frac{1}{2}$ and $|w|\leq \frac{1}{2}$. From the third fixed point equation, we obtain:
$$\frac{3}{4}\geq |w|+|w|^2\geq |w-w^2|=|3u-u^2+v| \geq 3|u|-|u|^2-|v|\geq\frac{3}{4}.$$
Hence all inequalities above must be equalities, requiring in particular that $|v|=1/2$. As shown in the previous section, this can only occur for $u=\pm \frac{i}{2}$ and $v=\frac{1}{2}$. However, for these values we have $|3u-u^2+v|>\frac{3}{4}$, contradiction. Hence $B_1$ is empty.The same argument as for ${\cal N}(-,+)$ shows that $B_2$ is also empty.\\ 

\noindent \fbox{\bf Computation of $B_3$.} As before, we parametrize $w=\frac{1}{2}e^{i\varphi}$, with $\varphi\in[0,\pi]$ by conjugation symmetry, and define:
$$F(u)=3u-u^2+\frac{1-\sqrt{1+4u^2}}{2},\qquad q(\varphi)=\frac{1}{2}e^{i\varphi}-\frac{1}{4}e^{2i\varphi}$$
We aim to solve $F(u)=q(\varphi)$ in the disk $D=\{u\in\mathbb{C}: |u|<1/2\}$. Since $B_1$ is empty, the equation has no solutions on $\partial D$ for any $\varphi\in[0,\pi]$. Hence, by the same Argument Principle considerations as in the previous section, the number $N(\varphi)$ of solutions in $D$, counted with multiplicity, is constant throughout the parameter interval. It is therefore sufficient to compute $N(0)$.

For $\varphi=0$, we have:
$$F(u)-q(0)=3u-u^2+v(u)-\frac{1}{4}$$
Since $|v(u)|\leq 1/2$ for all $u\in\overline{D}$, we obtain:
$$\left|-u^2+v(u)-\frac{1}{4}\right|\leq 1<\frac{3}{2}=|3u|\quad \text{ on }\partial D$$
The same strict inequality holds on circles of radius $r<1/2$ sufficiently close to $1/2$. Again by Rouch\'e's Theorem, $F(u)-q(0)$ has exactly one zero in $D$. Consequently, $N(\varphi)=1$ for all $\varphi\in[0,\pi]$.

In particular, the unique solution $u(\varphi)$ is simple for every $\varphi$, so that $F'(u(\varphi))\neq 0$ along the entire boundary. As in the previous section, differentiating $F(u(\varphi))=q(\varphi)$ gives:
$$c'(\varphi)=\frac{1-2u(\varphi)}{F'(u(\varphi))}\frac{i}{2}e^{i\varphi}(1-e^{i\varphi}).$$
Since $|u(\varphi)|<1/2$, this derivative vanishes only at $\varphi=0$. Moreover, since both $F$ and the map $c=u-u^2$ are locally conformal at $u(0)$, the cusp of the curve parametrized by $q(\varphi)$ at $\varphi=0$ is preserved under the transformation to the $c$-plane.

In conclusion, the boundary of the main equi-cardioid for ${\cal N}(+,+)$ consists exclusively of $B_3$, with a single cusp corresponding to $\varphi=0$, and is smooth everywhere else. This is not the same cusp as for the traditional Mandelbrot set.

\begin{figure}[h!]
\begin{center}
\includegraphics[width=0.48\textwidth]{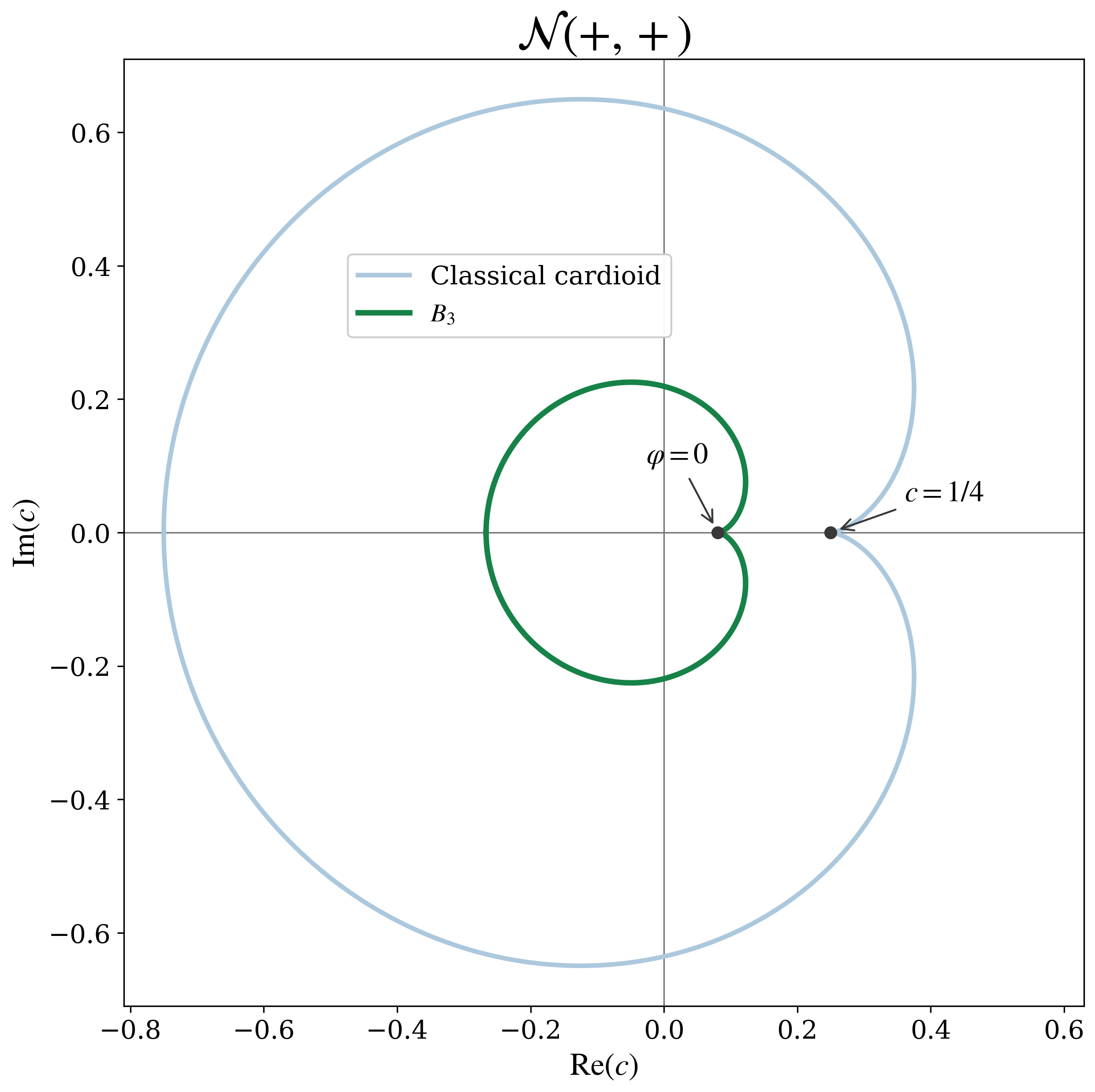}  
\caption{\small \emph{{\bf Boundary of the main cardioid for the network ${\cal N}(+,+)$.} The curve (illustrated in green) shows only one cusp at $c\simeq 0.08$ (corresponding to $\varphi=0$). The boundary of the classic Mandelbrot cardioid is shown for comparison, with the cusp at $c=\frac{1}{4}$.}}
\label{main_cardio_plus_plus}
\end{center}
\end{figure}

\subsection{Comparative analysis of the main cardioids for ${\cal N}(+,-)$ and ${\cal N}(-,-)$}

We will investigate the remaining two configurations simultaneously, taking advantage of a symmetry between their fixed point equations.

\begin{table}[ht]
\centering
\renewcommand{\arraystretch}{1.5}
\begin{tabular}{|l|l|}
\hline
${\cal N}(+,-)$ & ${\cal N}(-,-)$ \\
\hline
\multicolumn{2}{|c|}{\textbf{Change of variables}} \\
\hline
$u=z_1$ & $u=z_1$ \\
$v=z_2-z_1$ & $v=z_2-z_1$ \\
$w=z_3+z_1-z_2$ & $w=z_3-z_1-z_2$ \\
\hline
\multicolumn{2}{|c|}{\textbf{Fixed point equations}} \\
\hline
$c=u-u^2$ & $c=u-u^2$ \\
$v^2-v=u^2$ & $v^2-v=u^2$ \\
$w^2-w=v^2-u$ & $w^2-w=v^2+u$ \\
\hline
\end{tabular}
\end{table}
\noindent Notice that the last two fixed point equations for the two networks transform into one another under the change $u\mapsto -u$, with $v$ and $w$ unchanged. Since the stability conditions are also invariant under this transformation, the admissible regions in the $u$-plane for the two networks are symmetric with respect to the origin. However, this symmetry is not preserved under the transformation $c=u-u^2$ to the parameter plane, resulting in distinct geometries of the corresponding main cardioids. We will compute the boundary for ${cal N}(+,-)$ first, then we will use the symmetry in the $u$ domain to obtain the boundary for ${cal N}(-,-)$.

\begin{figure}[h!]
\begin{center}
\includegraphics[width=0.48\textwidth]{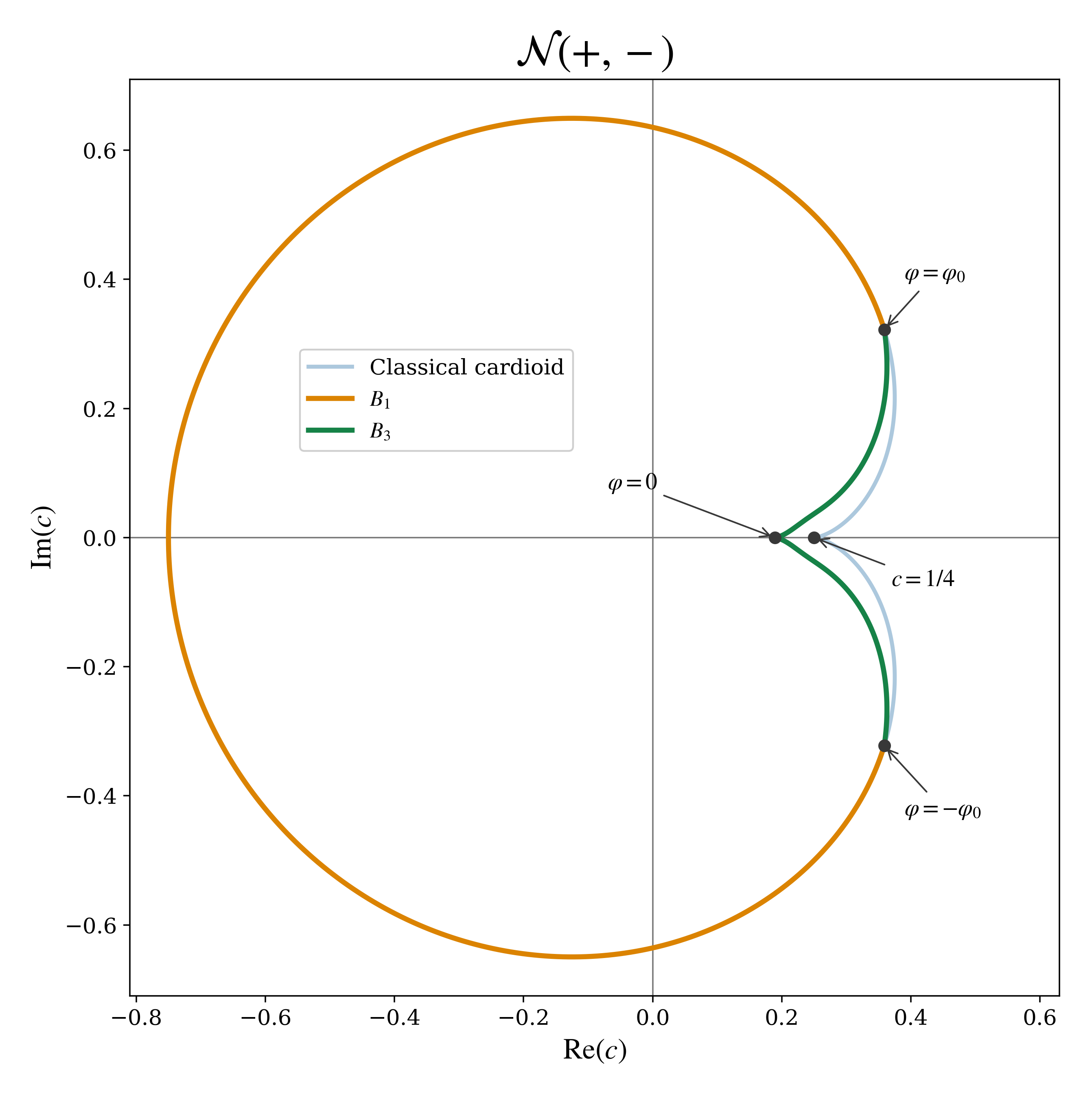}  
\includegraphics[width=0.48\textwidth]{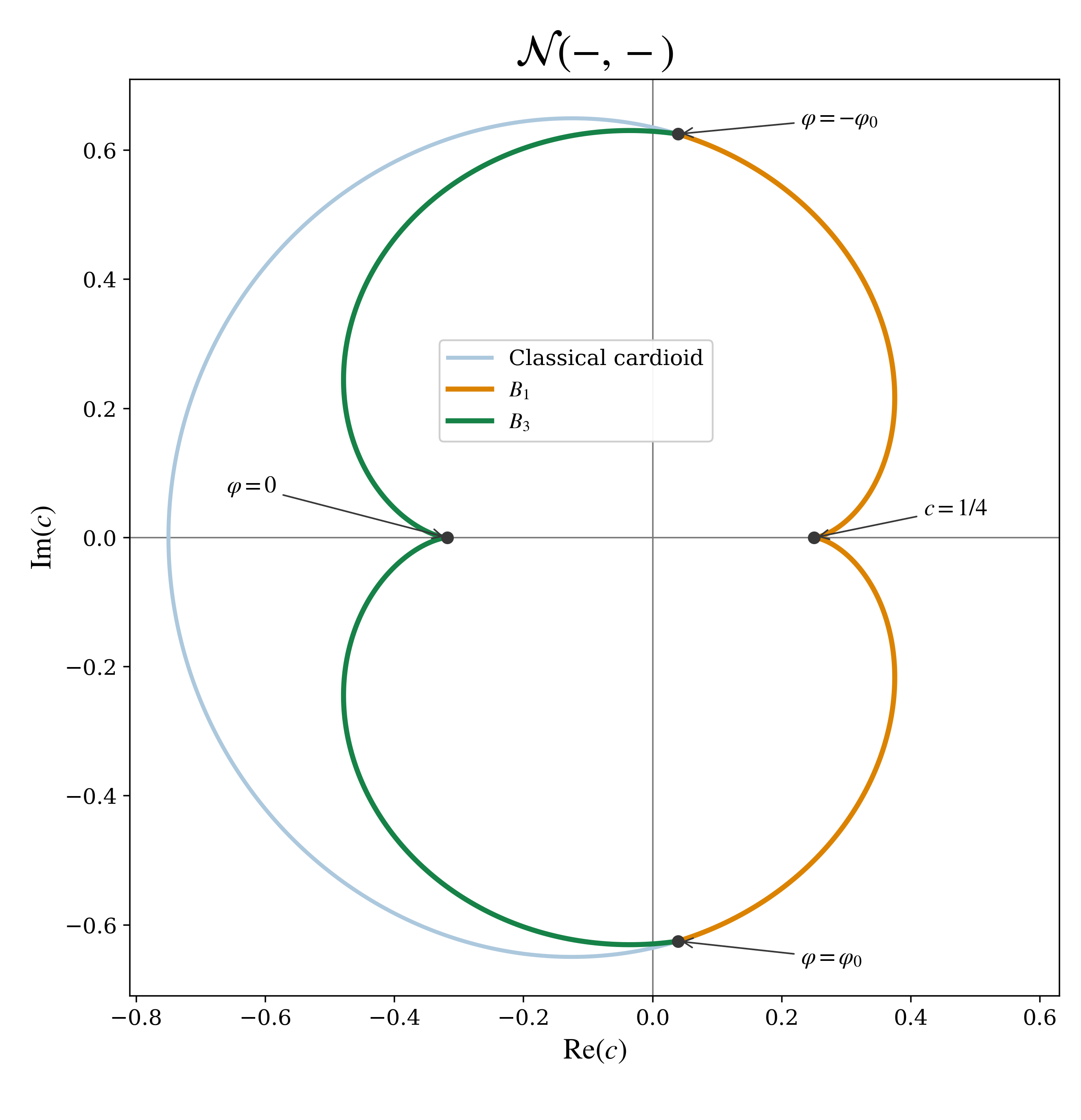}
\caption{\small \emph{{\bf Boundaries of the main equi-cardioids for the networks ${\cal N}(+,-)$ (left) and ${\cal N}(-,-)$ (right).} The boundary pieces $B_1$ and $B_3$ are illustrated in orange and green, respectively, with the classical Mandelbrot cardioid shown in light blue for comparison. While both configurations exhibit a cusp along $B_3$ at $\varphi=0$, these cusps have opposite orientations and lie on opposite sides of the origin. The cusp of the classical Mandelbrot cardioid at $c=1/4$ is preserved only for ${\cal N}(-,-)$. In both configurations, $B_1$ and $B_3$ meet at two transverse corners.}}
\label{main_cardio_minus_minus}
\end{center}
\end{figure}

\noindent \fbox{\bf Computation of $B_1$.} We the same approach and steps as for ${\cal N}(-,+)$. We start by parametrizing $u=\frac{1}{2}e^{i\theta}$, with $\theta \in [0,\pi]$. The admissible branch for $v$ remains $\ds v_{-}=\frac{1-\sqrt{1+4u^2}}{2}$, for all $\theta \in [0,\pi]$. We then compute the constraints for the admissible branch for the third component: $$w_{-}=\frac{1-\sqrt{\Delta}}{2}, \quad \text{ where } \quad \Delta = 1+4u^2-4u+4v$$
\noindent The stability condition $|w|\leq \frac{1}{2}$ can be again rewritten as $|\Delta|^2 \leq 2(|\Delta|+\text{Re} \Delta)$, for which we distinguish the same two cases:\\

\noindent {\bf Case 1: $0 \leq \theta \leq \frac{\pi}{2}$.} With the same notation as before, $x=\cos \theta \in [0,1]$ and $s=\sqrt{x(x+1)}-x \in [0,\sqrt{2}-1]$, we obtain:
\begin{eqnarray*}
\text{Re} \Delta &=& 2(x^2+1-2x-s)\\
\text{Im} \Delta &=& 2\sqrt{\frac{1-x}{1+x}}(x^2-x-1-s)\\
\end{eqnarray*}

\noindent Then
\begin{eqnarray*}
\frac{|\Delta|^2}{4} &=& 2-2x+x^2-2xs\\
\end{eqnarray*}
\noindent and the stability condition becomes in this case
$$1+(1-2x)s \leq \sqrt{2-2x+x^2-2xs}$$
\noindent Substituting $x=\frac{s^2}{1-2s}$, this becomes
$$R(s) = 2s^5+5s^4+4s^3+s^2-4s+1 \geq 0$$
\noindent Unlike the polynomial $P(s)$ for ${\cal N}(-,+)$, the polynomial $R(s)$ is strictly convex:
$$R''(s)=40s^3+60s^2+24s+2>0$$
\noindent Together with $R(0)>0$ and $R(\sqrt{2}-1)<0$, this implies that there exists a unique root $s_0 \in (0,\sqrt{2}-1)$, and that $R'(s_0)<0$. The stability condition translates in this case into $s \in [0,s_0]$, which corresponds to $\theta_0 \leq \theta \leq \frac{\pi}{2}$, where $\ds \theta_0=\cos^{-1} \left( \frac{s_0^2}{1-2s_0} \right)$.\\

\noindent {\bf Case 2: $\frac{\pi}{2} \leq \theta \leq \pi$.} Same as before, we call $y=-cos \theta \in [0,1]$ and $t = \sqrt{y(1+y)}-y$. Then the admissible branches are $2u = -y +i\sqrt{1-y^2}$ and $2v = 1-\sqrt{y(1+y)} + i\sqrt{y(1-y)}$. The stability condition $|\Delta|^2 \leq 2(|\Delta|+\text{Re} \Delta)$ can be rewritten using 
\begin{eqnarray*}
\text{Re} \Delta &=& 2(y^2+1-t)\\
\text{Im} \Delta &=& -2\sqrt{\frac{1-y}{1+y}}(y^2+y+1-t)\\
\frac{|\Delta|^2}{4} &=& 2+2y+y^2-2t(y+2)
\end{eqnarray*}
as
$$1+2y-(2y+3)t \leq \sqrt{2+2y+y^2-2t(y+2)}$$
\noindent Substituting $y=\frac{t^2}{1-2t}$, for $0 \leq t \leq \sqrt{2}-1 \leq \frac{1}{2}$, the condition is equivalent with 
$$S(t)= 2t^5-15t^4+32t^3-15t^2+1>0$$
\noindent If we rewrite
$$S(t) = 2t^5+2t^3 +1 -15t^2(1-t)^2$$
\noindent we can notice that $S(t) \geq 1 - \frac{15}{16}>0$ for $0<t<\frac{1}{2}$. Hence the stability condition is satisfied for every $\theta$ in Case 2.\\

\noindent Combining the two cases, we conclude that for ${\cal N}(+,-)$ the boundary piece $B_1$ consists of the arc of the classical Mandelbrot cardioid parametrized by $\theta\in[\theta_0,\pi]$ and its conjugate symmetric arc (yellow curve in Figure~\ref{main_cardio_minus_minus}, left panel). By the symmetry $u\mapsto -u$ established above, the corresponding angular interval for ${\cal N}(-,-)$ is $\theta\in[0,\pi-\theta_0]$, together with its conjugate symmetric interval (yellow in Figure~\ref{main_cardio_minus_minus}, right panel). Interestingly, while the cusp of the classical Mandelbrot cardioid is lost for ${\cal N}(+,-)$, it is preserved for ${\cal N}(-,-)$.\\

\noindent \fbox{\bf Computation of $B_2$.} As in the analysis of ${\cal N}(-,+)$, the conditions $|v|=\frac{1}{2}$ and $|u|\leq \frac{1}{2}$ can only be satisfied simultaneously for $v=\frac{1}{2}$ and $u=\pm i/2$. Unlike in the previous two configurations, however, these values of $u$ are admissible along $B_1$ for both ${\cal N}(+,-)$ and ${\cal N}(-,-)$. Hence, for both networks, $B_2$ consists of the two points $c=1/4\pm i/2$, which are already part of $B_1$, and therefore contributes no additional arcs to the boundary of the main cardioid.\\

\noindent\fbox{\bf Computation of $B_3$.} We will carry out the computations for ${\cal N}(+,-)$, then use the symmetry to interpret them for ${\cal N}(-,-)$. We parametrize $w=\frac{1}{2}e^{i\varphi}$, with $\varphi\in[0,\pi]$ by conjugation symmetry. From the third fixed point equation $w^2-w=v^2-u$, we obtain the equation $F(u)=q(\varphi)$, where
$$
F(u)=u-v^2(u),\qquad v(u)=\frac{1-\sqrt{1+4u^2}}{2},\qquad q(\varphi)=\frac{1}{2}e^{i\varphi}-\frac{1}{4}e^{2i\varphi}.
$$
As before, we are looking for solutions in the closed disk $\overline{D}=\{u\in\mathbb{C}, |u|\leq 1/2\}$. From the computation of $B_1$, we know that the only points of $B_1\cap B_3$ correspond to $u=\frac{1}{2}e^{\pm i\theta_0}$, with corresponding values $w=\frac{1}{2}e^{\pm i\varphi_0}$, for some $\varphi_0\in(0,\pi)$. Hence $F(u)-q(\varphi)$ has no zeros on $\partial D$ for $\varphi\in[0,\pi]$, except at $\varphi=\varphi_0$. By the same Argument Principle considerations as in Section 2.1, the number $N(\varphi)$ of zeros of $F(u)-q(\varphi)$ in $D$, counted with multiplicity, is constant on each of the intervals $[0,\varphi_0)$ and $(\varphi_0,\pi]$. It is therefore sufficient to compute $N(0)$ and $N(\pi)$.

\begin{itemize}
\item When $\varphi=0$, we have $q(0)=1/4$, hence
$$
F(u)-q(0)=u-\frac{1}{4}-v^2(u).
$$
On $\partial D$, we have
$$
\left|u-\frac{1}{4}\right|\geq\frac{1}{4}\geq|v(u)|^2.
$$
Equality in the first inequality occurs only for $u=1/2$, while equality in the second occurs only for $u=\pm i/2$. Since the two equalities cannot occur simultaneously, we obtain
$$
\left|u-\frac{1}{4}\right|>|v(u)|^2\qquad\text{on }\partial D.
$$
By continuity, the same strict inequality holds on circles of radius $r<1/2$ sufficiently close to $1/2$. By Rouch\'e's Theorem, $F(u)-q(0)$ has the same number of zeros in $D$ as $u-1/4$, hence $N(0)=1$.

\item When $\varphi=\pi$, we have $q(\pi)=-3/4$. However, for all $u\in D$,
$$
|F(u)|=|u-v^2(u)|\leq|u|+|v(u)|^2<\frac{1}{2}+\frac{1}{4}=\frac{3}{4}.
$$
Hence $F(u)-q(\pi)$ has no zeros in $D$, implying that $N(\pi)=0$.
\end{itemize}

In conclusion, the number of solutions in $D$, counted with multiplicity, is given by
$$
N(\varphi)=\begin{cases}
1, & 0\leq\varphi<\varphi_0,\\
0, & \varphi_0<\varphi\leq\pi.
\end{cases}
$$
At $\varphi=\varphi_0$, there is a solution on $\partial D$, corresponding to the junction of $B_1$ and $B_3$. There are no additional solutions in $D$ at $\varphi=\varphi_0$, since any such solution would persist, counted with multiplicity, for nearby values of $\varphi>\varphi_0$. Accounting for conjugation symmetry, we conclude that $B_3$ consists of a single branch parametrized by $\varphi\in[-\varphi_0,\varphi_0]$, with $c(\varphi)=u(\varphi)-u^2(\varphi)$. Moreover, since the unique solution $u(\varphi)$ in $D$ is simple for every $\varphi\in(-\varphi_0,\varphi_0)$, we have $F'(u(\varphi))\neq 0$ along $B_3$, except possibly at its two junctions with $B_1$.\\

\noindent When considering the $B_3$ boundary piece for ${\cal N}(-,-)$, since $v(u)$ is an even function, the equations $u-v^2(u)=q(\varphi)$ transforms into $-u-v^2(u)=q(\varphi)$  (under the change $u\mapsto -u$). Hence, if $u(\varphi)$ denotes the admissible solution for ${\cal N}(+,-)$, the corresponding admissible solution for ${\cal N}(-,-)$ is $-u(\varphi)$, for the same angular interval $\varphi\in[-\varphi_0,\varphi_0]$. The boundary piece $B_3$ for each network is therefore parametrized as follows:
$$
\begin{array}{c|c}
{\cal N}(+,-) & {\cal N}(-,-) \\[2mm]
c(\varphi)=u(\varphi)-u^2(\varphi) & c(\varphi)=-u(\varphi)-u^2(\varphi)
\end{array}
$$
This allows us to investigate the geometry of the two boundary curves simultaneously, using the same solution $u(\varphi)$ of $F(u)=q(\varphi)$, where $F(u)=u-v^2(u)$.\\

\noindent\fbox{\bf Locating cusps on $B_3$.} Since the unique solution $u(\varphi)$ is simple for $-\varphi_0<\varphi<\varphi_0$, we have $F'(u(\varphi))\neq 0$ throughout this interval. Differentiating $F(u(\varphi))=q(\varphi)$, we obtain:
$$
\begin{array}{c|c}
{\cal N}(+,-) & {\cal N}(-,-) \\[3mm]
\displaystyle c'(\varphi)=\frac{1-2u(\varphi)}{F'(u(\varphi))}q'(\varphi) & \displaystyle c'(\varphi)=\frac{-1-2u(\varphi)}{F'(u(\varphi))}q'(\varphi)
\end{array}
$$
Since $|u(\varphi)|<1/2$ in the interior of $B_3$, neither numerator vanishes. Hence, for both networks, the only cusp candidate in the interior of $B_3$ corresponds to
$$
q'(\varphi)=\frac{i}{2}e^{i\varphi}(1-e^{i\varphi})=0,
$$
i.e., to $\varphi=0$. Since $F'(u(0))\neq 0$ and both maps $u\mapsto u-u^2$ and $u\mapsto -u-u^2$ have nonzero derivatives at $u(0)$, the cusp of the classical cardioid parametrized by $q(\varphi)$ is preserved under the respective locally conformal transformations to the parameter plane.

We will now show that the two cusps have opposite orientations. By uniqueness and conjugation symmetry, the solution $u(0)$ of $F(u)=1/4$ is real. Moreover, since
$$
F(0)=0<\frac{1}{4},\qquad F\left(\frac{1}{2}\right)=\frac{2\sqrt{2}-1}{4}>\frac{1}{4},
$$
continuity and uniqueness imply that $0<u(0)<1/2$. Differentiating $F(u)=u-v^2(u)$, we have
$$
F'(u)=1-2u+\frac{2u}{\sqrt{1+4u^2}},
$$
so that $F'(u(0))>0$. Since $q'(0)=0$ and $q''(0)=1/2$, we obtain:
$$
\begin{array}{c|c}
{\cal N}(+,-) & {\cal N}(-,-) \\[3mm]
\displaystyle c''(0)=\frac{1-2u(0)}{2F'(u(0))}>0 & \displaystyle c''(0)=\frac{-1-2u(0)}{2F'(u(0))}<0
\end{array}
$$
Hence the two cusps have opposite orientations, opening towards the positive real direction for ${\cal N}(+,-)$ and towards the negative real direction for ${\cal N}(-,-)$. Their locations on the real axis satisfy
$$
\begin{array}{c|c}
{\cal N}(+,-) & {\cal N}(-,-) \\[2mm]
0<c(0)<1/4 & -3/4<c(0)<0.
\end{array}
$$
In particular, the symmetry between the fixed point equations of the two networks provides an analytical explanation for the emergence of the inverted cusp on the negative real axis for ${\cal N}(-,-)$.\\

\noindent \fbox{\bf Transversality at $B_1\cap B_3$.} For ${\cal N}(+,-)$, the same argument as in Section 2.1 applies, with the polynomial $P(s)$ replaced by $R(s)$. Recall that $s_0\in(0,\sqrt{2}-1)$ satisfies $R(s_0)=0$ and $R'(s_0)<0$. Since $x=\cos\theta=s^2/(1-2s)$, we have
$$
-\sin\theta=\frac{2s(1-s)}{(1-2s)^2}\,s'(\theta),
$$
which shows that $s'(\theta_0)\neq 0$. Suppose, by contradiction, that the derivative of $|w|^2$ with respect to $s$ vanishes at $s_0$. Since $|w|=1/2$ at the junction, the expression $|\Delta|-2\operatorname{Re}\sqrt{\Delta}=4|w|^2-1$ and its derivative must both vanish at $s_0$. As in Section 2.1, it follows by taking differences of squares twice that the expression
$$
\frac{|\Delta|^2}{4}-\left(\frac{|\Delta|^2}{4}-\frac{\operatorname{Re}\Delta}{2}\right)^2=\frac{R(s)}{1-2s}
$$
and its derivative must also vanish at $s_0$. However,
$$
\left.\frac{d}{ds}\left(\frac{R(s)}{1-2s}\right)\right|_{s=s_0}=\frac{R'(s_0)}{1-2s_0}<0,
$$
which is a contradiction. Consequently,
$$
\left.\frac{d|w|^2}{d\theta}\right|_{\theta=\theta_0}=\left.\frac{d|w|^2}{ds}\right|_{s=s_0}s'(\theta_0)\neq 0.
$$
Since $|w|^2$ is constant along $B_3$, the two boundary pieces are transversal in the $w$-plane at their junctions.

To transfer this conclusion to the parameter plane, note that at the junction $u_0=\frac12 e^{i\theta_0}$ we have $u_0\neq\pm i/2$ and $w_0\neq 1/2$, so the branches defining $v$ and $w$ are holomorphic locally. Differentiating $F(u)=w-w^2$ along $B_1$ gives
$$
F'(u)\frac{du}{d\theta}=(1-2w)\frac{dw}{d\theta}.
$$
The nonzero derivative of $|w|^2$ at the junction implies that $dw/d\theta\neq 0$ there, and hence $F'(u_0)\neq 0$. It follows that the transformation from the $w$-plane to the $u$-plane is locally conformal at the junction. Since $u_0\neq\pm 1/2$, both maps $u\mapsto u-u^2$ and $u\mapsto -u-u^2$ are also locally conformal at $u_0$. Thus transversality is preserved in the parameter planes for both ${\cal N}(+,-)$ and ${\cal N}(-,-)$, and the junctions of $B_1$ and $B_3$ are transverse corners.\\

\noindent In conclusion, the boundary of the main cardioid for ${\cal N}(+,-)$ has a single cusp on the positive real axis, whereas for ${\cal N}(-,-)$ it has two cusps: the classical cusp at $c=1/4$ and the inverted cusp on the negative real axis. Both boundaries exhibit transverse corners at the junctions of $B_1$ and $B_3$.

\section{Conclusions and discussion}

\subsection{Comparison between the main equi-cardioids and the equi-M sets}

Our analysis revealed a remarkable diversity in the geometry of the main equi-cardioids, despite the relatively minor differences between the four network architectures. In particular, we identified mechanisms responsible for the preservation or disappearance of the classical Mandelbrot cusp, the emergence of additional cusps, and changes in their location and orientation. Perhaps the most compelling comparison is between ${\cal N}(-,+)$ and ${\cal N}(+,-)$, which have identical numbers of positive and negative connections, yet exhibit substantially different geometries, with three cusps in the former case and only one in the latter. Moreover, the comparison between ${\cal N}(+,-)$ and ${\cal N}(-,-)$ illustrates how changing the sign of a single connection can reverse the orientation of a cusp and move it to the negative real half-axis.

\begin{figure}[h!]
\begin{center}
\includegraphics[width=0.4\textwidth]{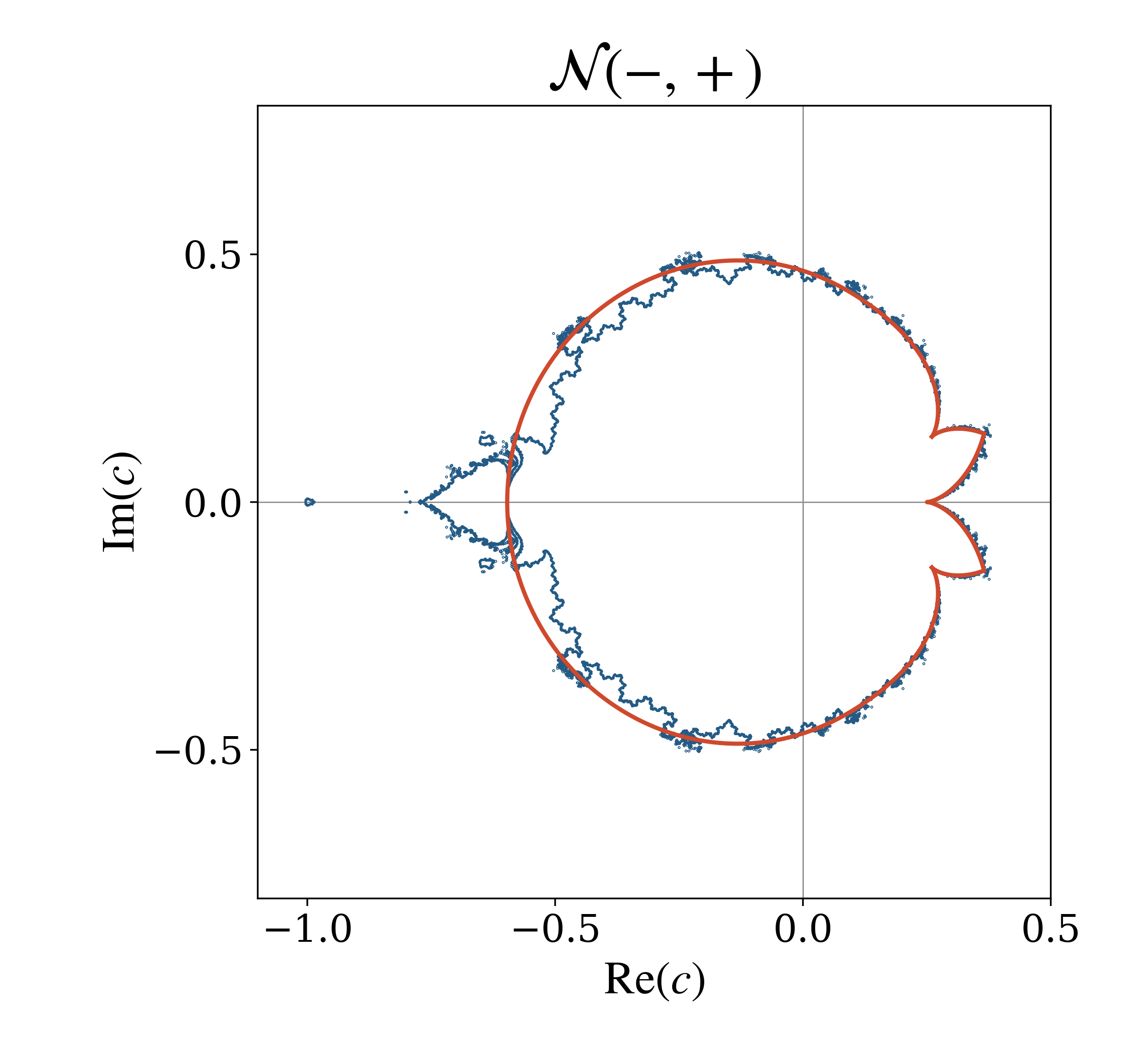}  
\includegraphics[width=0.4\textwidth]{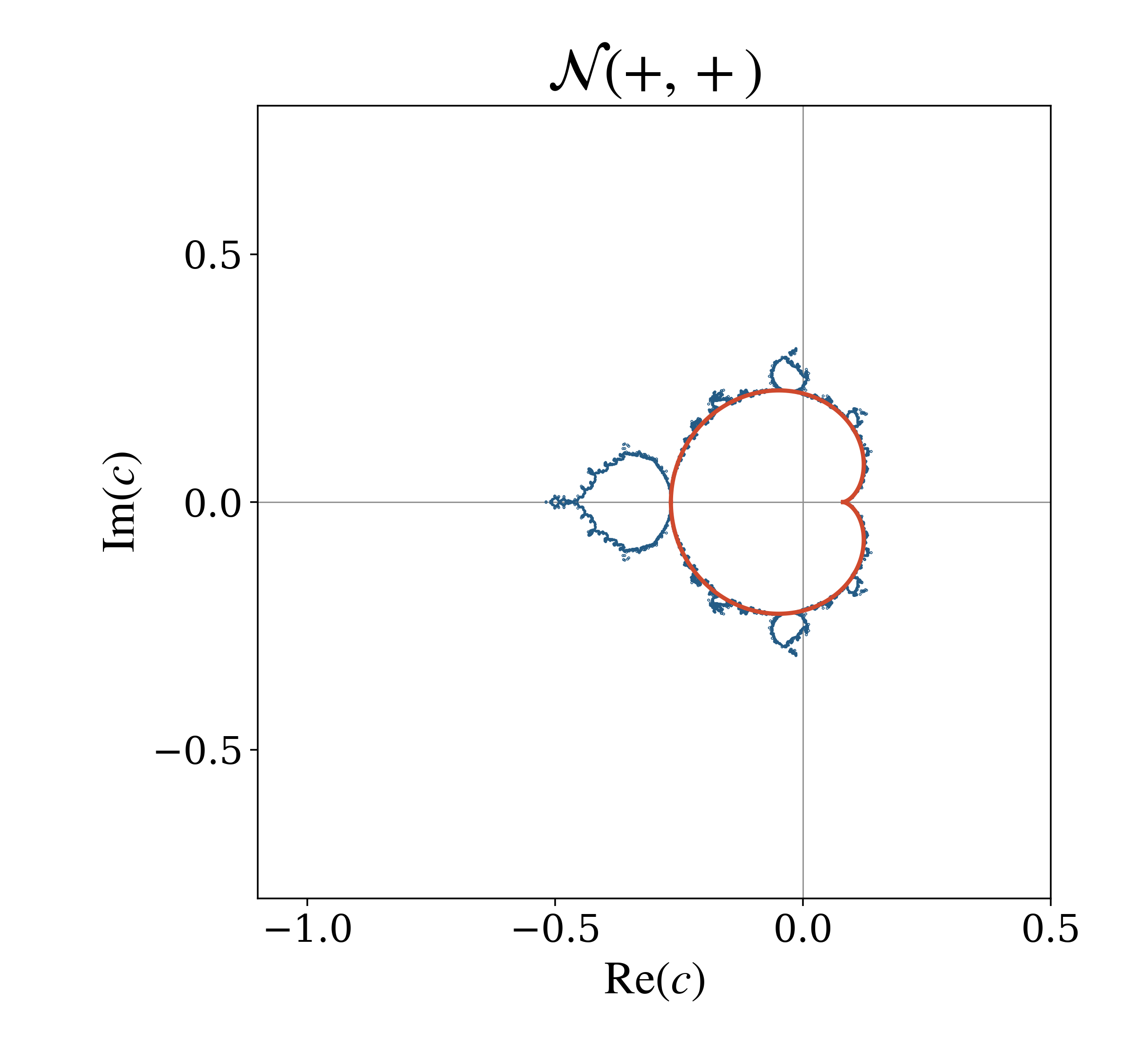}  \\
\includegraphics[width=0.4\textwidth]{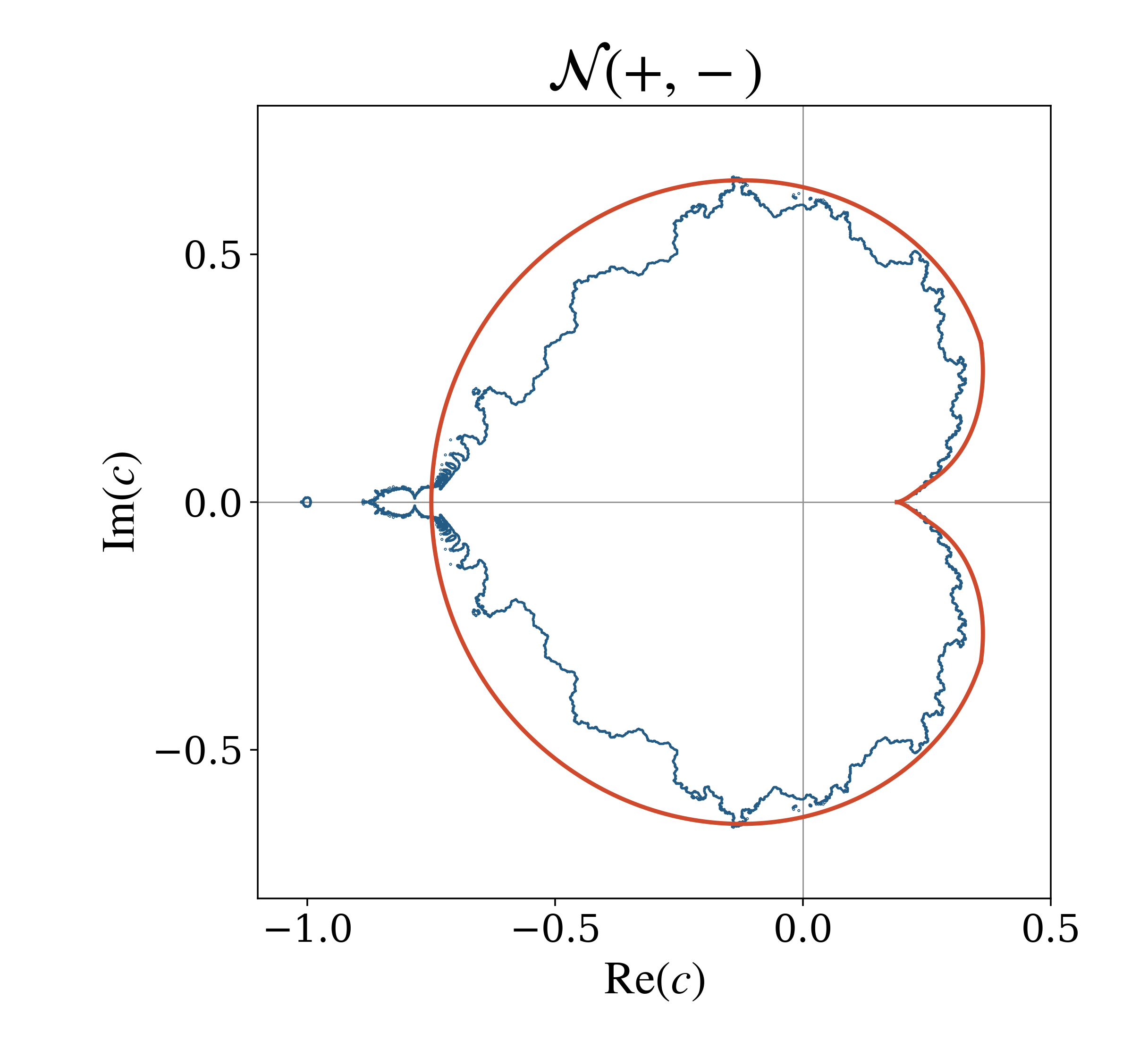}  
\includegraphics[width=0.4\textwidth]{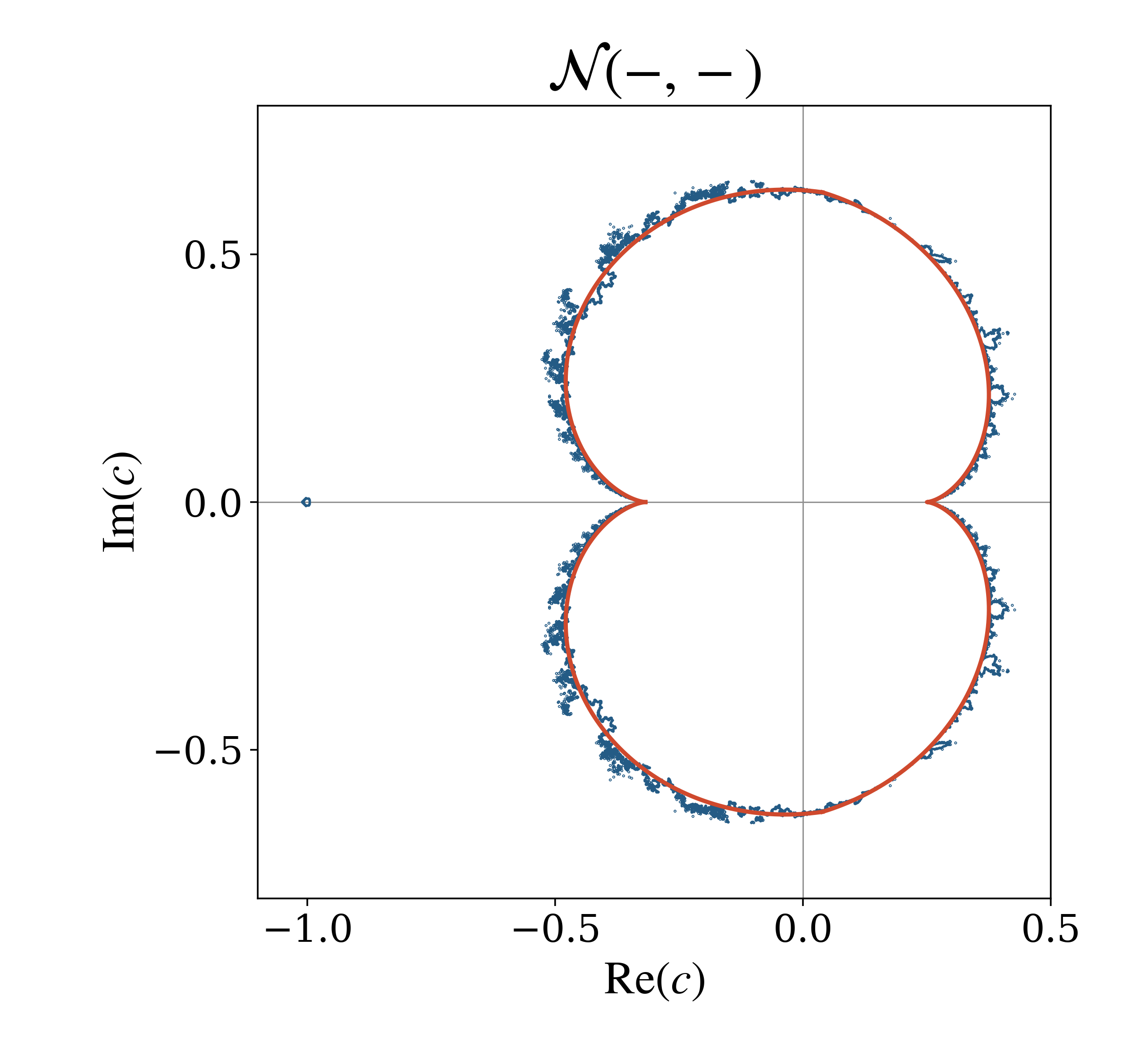}  
\caption{\small \emph{{\bf Comparison between the equi-M set and the main cardioid.} For each of the four networks in question (as labeled), the contour of the equi-M set is shown in blue, and main cardioid is shown in red.}}
\label{comparison}
\end{center}
\end{figure}

However, the equi-M set (defined as the postcritically bounded locus) is generally considerably easier and computationally less expensive to approximate than the parameter loci associated with specific attracting combinatorics, including the main equi-cardioid itself. This is particularly relevant in the context of large networks derived from empirical data, such as brain connectomes or social networks. As we pointed out in our previous work, unlike in the case of a single quadratic map, the main equi-cardioid of a network need not be entirely contained in its equi-M set. Hence, while one can still investigate the combinatorics of the critical orbit throughout the equi-M set, one cannot expect its geometry to be organized into mutually disjoint regions associated with attracting periodic orbits, in the familiar manner of the classical Mandelbrot set.

Nevertheless, we also observed in our previous numerical investigations that the boundary of the equi-M set tends to follow remarkably closely that of the main equi-cardioid in the vicinity of its singularities, particularly its cusps. This suggests that, although the geometry of the equi-M set may not provide a comprehensive description of the underlying combinatorics, it may capture essential aspects of these combinatorics locally, in the vicinity of such distinctive geometric features. Establishing this correspondence analytically would provide a stronger theoretical foundation for interpreting the geometry of network equi-M sets and, in particular, for using their cusp-like features as descriptors in the comparison and classification of networks derived from empirical data.

While establishing such a result is beyond the scope of the present paper, we illustrate this correspondence for the four networks investigated here. In Figure~\ref{comparison}, we superimpose the analytically computed boundaries of the main equi-cardioids on the numerically computed contours of the corresponding equi-M sets.

One interesting observation and potential direction of investigation involves breaking connectedness, which we believe emerges in three-dimensional networks, and which is nicely illustrated in this small family, where the three sets ${\cal N}(-,+)$, ${\cal N}(+,-)$ and ${\cal N}(-,-)$ all appear to be disconnected. While it is easy to show that $c=0$ and $c=-1$ both belong to the set in all three cases, finding a disconnect between them may require different approaches. For ${\cal N}(-,-)$, we already sketched the proof in previous work~\cite{radulescu2019asymptotic}: one can capitalize the fact that the only parameter with $\text{Re}(c)=-\frac{3}{4}$ that can be in the equi-M set is $c=-\frac{3}{4}$, since the nonreal candidates fail boundedness of the first component $z_1$ (they are not in the classical Mandelbrot set). However, one can notice that, for  $c=-\frac{3}{4}$, the third component $z_3(6)>\frac{3}{2}$ and henceforth
$$z_3(n+1) -\frac{3}{2} > 3\left( z_3(n) - \frac{3}{2} \right),$$
\noindent making $z_3 \to \infty$. This concludes that the line $\text{Re}(c)=-\frac{3}{4}$ acts as a separation between a connected component of ${\cal N}(-,-)$ containing $c=-1$ and one containing $c=0$.

The technique does not apply directly to ${\cal N}(-,+)$ and ${\cal N}(+,-)$. However, a computer-assisted computation established that, in both cases, the entire line $\text{Re}(c)=-\frac{9}{10}$ lies outside the corresponding equi-M set, confirming their disconnectedness as well. Specifically, by subdividing the interval $0\leq\text{Im}(c)\leq 2$ and bounding the critical iterates using interval arithmetic, we verified that the escape radius is exceeded within at most 10 and 20 iterations for ${\cal N}(-,+)$ and ${\cal N}(+,-)$, respectively.

This observation is particularly interesting in light of our original suspicion that the loss of connectedness of the equi-M set may be associated with the emergence of singularities in the boundaries of its underlying combinatorial loci. Our results show that the emergence of an inverted cusp in the main equi-cardioid is not necessary for the equi-M set to become disconnected. However, this does not exclude the possibility that the underlying mechanism involves a singularity in the boundary of a parameter locus associated with attracting periodic orbits of higher period. The behavior of these loci, which we did not investigate in the present paper, constitutes an interesting direction for deeper analytical work.

\subsection{Implications for CQNs generated from connectome data}

As mentioned in the introduction, one of the main motivations for the present study came from our previous investigations of complex quadratic networks constructed from structural and functional brain connectomes \cite{radulescu2025connectomes}. One of the most distinctive geometric features separating the equi-$M$ sets of the two types of connectomes was the position and orientation of their cusps. While the equi-M sets corresponding to structural (unsigned) connectomes consistently exhibited a cusp on the right and a tail extending to the left, those corresponding to functional (signed) connectomes exhibited a much broader range of geometries, including sets with two oppositely oriented cusps, as well as sets with a prominent inverted cusp on the left and a tail extending to the right.

This observation was particularly intriguing in light of the invariance of the quadratic map under sign reversal. Indeed, reversing the signs of all entries in the connectivity matrix leaves the network iteration, and hence its equi-$M$ set, unchanged. Consequently, the emergence of an inverted cusp cannot be attributed simply to an increasing prevalence of negative connections. Rather, our observations suggested that the functional connectomes realized particular combinations of positive and negative connection weights conducive to the emergence of these geometric features. The present study provides analytical support for this interpretation, by identifying, in a much simpler family of networks, explicit combinatorial mechanisms through which these features can emerge. In particular, the configuration ${\cal N}(-,-)$ reproduces the coexistence of two oppositely oriented cusps observed in our connectome data.

A second observation from the same study further motivates our interest in the dynamical effects of signed connectivity. For each functional connectome, we computed the equi-$M$ set not only for the original signed network, but also for three associated networks: the absolute-value network, the positive subnetwork, and the negative subnetwork. While the equi-M sets of the original functional connectomes exhibited considerable variability in both size and shape across subjects, the sets corresponding to the associated networks were, to numerical precision, scaled copies of the classical Mandelbrot set. Thus, by either eliminating the distinction between positive and negative connections or considering the two types of connections in isolation, we lost much of the geometric individuality that characterized the dynamics of the original networks.

It is particularly remarkable that, in this experiment, the reduction of geometric diversity was accompanied by a reduction in apparent dynamical complexity: despite the high dimensionality and intricate architecture of the associated networks, their equi-$M$ sets recovered the familiar geometry of a single quadratic map. This does not imply that their dynamics are equivalent to those of a single node, but rather that much of the complexity reflected in the geometry of the original equi-$M$ sets was no longer detectable. Furthermore, this phenomenon cannot be attributed simply to the transition from a signed to an unsigned network, since the equi-$M$ sets of the structural connectomes, although unsigned, also exhibited significant geometric variability.

While the present study does not provide an analytical explanation for this latter phenomenon, it reinforces the interpretation suggested by our numerical investigations: that a substantial part of the dynamical complexity of signed networks emerges from the interplay between their positive and negative connections, and cannot be understood by considering either type of connection independently.

\subsection{Broader implications for the study of signed networks}

The results of this study raise a more general question concerning the extent to which conventional structural characterizations of networks capture those aspects of their architecture that are essential to their dynamics. In many applications of network science, particularly in the study of correlation-based networks, negative connection weights are either discarded or replaced by their absolute values before computing graph-theoretical measures \cite{hallquist2018graph,masuda2025introduction}. Another common approach is to characterize the positive and negative subnetworks separately. While these approaches may be motivated by computational considerations, by limitations in the applicability of traditional graph-theoretical measures, or by difficulties in interpreting negative connection weights, they can obscure the organizational relationships between positive and negative connections that are essential to the emerging dynamics.

The simple family of networks investigated in this paper provides an explicit illustration of this limitation. All four configurations have identical underlying directed graphs and identical absolute-value connectivity matrices. Hence any graph-theoretical measure computed exclusively from the absolute-value matrices would render the four networks indistinguishable. Furthermore, the comparison between ${\cal N}(-,+)$ and ${\cal N}(+,-)$ establishes that even accounting for the number of positive and negative connections, without accounting for their placement, may be insufficient to capture qualitative differences in the dynamics.

Considerable progress has been made toward extending traditional graph-theoretical measures to signed networks, including measures of modularity, centrality and clustering \cite{rubinov2011weight,costantini2014generalization}. Our results suggest that further attention should be devoted to identifying specific organizational patterns of positive and negative connections and understanding their dynamical significance. In particular, rather than treating negative connections as an additional statistical attribute of a network, it may be more informative to investigate how the signs of individual connections interact with one another and with their placement in the underlying network topology.

An important direction for future work is to identify more general combinatorial mechanisms responsible for the geometric features observed in this study, and to investigate whether these mechanisms persist in higher-dimensional networks and in networks incorporating feedback. Within the framework of complex quadratic networks, a particularly interesting question remains whether the emergence of inverted cusps is related to the loss of connectedness of the equi-M set. More broadly, the mathematical tractability of complex quadratic networks makes them a useful framework for investigating which aspects of signed network architecture are essential to the emergence of collective dynamics.

\section*{Acknowledgments}

The first author acknowledges the use of ChatGPT (OpenAI) as an assistance tool in performing and checking some of the computations and in developing numerical visualization code in Python. The authors take full responsibility for the mathematical results and the final content of the paper.

\bibliographystyle{unsrt}
\bibliography{references}

\end{document}